\documentclass[10pt,letterpaper]{article}

\usepackage[T1]{fontenc}
\usepackage[utf8]{inputenc}
\usepackage{newtxtext,newtxmath}
\usepackage{microtype}
\usepackage[letterpaper,top=0.68in,bottom=0.72in,left=0.74in,right=0.74in,
            headheight=15pt,headsep=16pt,footskip=26pt]{geometry}
\usepackage{graphicx}
\usepackage{xcolor}
\usepackage{tikz}
\usetikzlibrary{arrows.meta,positioning,calc}
\usepackage{booktabs}
\usepackage{float}
\usepackage{array}
\usepackage{tabularx}
\usepackage{needspace}
\usepackage{enumitem}
\usepackage{amsmath}
\usepackage{titlesec}
\usepackage{fancyhdr}
\usepackage[font=small,labelfont={bf,rm},labelsep=period]{caption}
\usepackage[numbers,square,sort&compress]{natbib}
\usepackage[most]{tcolorbox}
\usepackage{mathtools}
\usepackage{semantic}
\usepackage{hyperref}
\usepackage{cleveref}

\definecolor{Cobalt}{HTML}{1951E5}
\definecolor{Teal}{HTML}{39BCAE}
\definecolor{Ink}{HTML}{192238}
\definecolor{Subtle}{HTML}{637084}
\definecolor{SoftRule}{HTML}{DDE4EF}
\definecolor{Pale}{HTML}{F5F8FC}
\definecolor{PaleBlue}{HTML}{EDF3FF}
\hypersetup{colorlinks=true,linkcolor=Cobalt,citecolor=Cobalt,urlcolor=Cobalt,
  pdftitle={PANSci: Physics-Aware Neuro-Symbolic Program Synthesis for Computational Science},
  pdfauthor={Vansh Sharma, Zheng Guo, Xinyu Wang, and Venkat Raman}}

\newcommand{\papertitle}{PANSci: Physics-Aware Neuro-Symbolic\\Program Synthesis for Computational Science}
\newcommand{\papersubtitle}{}
\newcommand{\paperauthors}{%
  Vansh Sharma\textsuperscript{1,3,*},\quad
  Zheng Guo\textsuperscript{1,2},\quad
  Xinyu Wang\textsuperscript{2,3},\quad
  Venkat Raman\textsuperscript{1,3}}
\newcommand{\paperdate}{December 2026}
\newcommand{\paperaffiliations}{%
  \textsuperscript{1}Department of Aerospace Engineering, University of Michigan, Ann Arbor, MI, US\\[2pt]
  \textsuperscript{2}Department of Electrical Engineering and Computer Science, University of Michigan, Ann Arbor, MI, US\\[2pt]
  \textsuperscript{3}Center for Prediction, Reasoning \& Intelligence for Multiphysics Exploration (C-PRIME), University of Michigan, Ann Arbor, MI, US}
\newcommand{\papercorrespondence}{Vansh Sharma (\href{mailto:vanshs@umich.edu}{vanshs@umich.edu})}

\newcommand{\tinfer}[3]{{#1} \vdash {#2} \Rightarrow {#3}}

\newcommand{\lib}{\Lambda}
\newcommand{\ctx}{\Gamma}
\newcommand{\eif}[2]{\texttt{if}\ {#1}\ \texttt{then}\ {#2}}
\newcommand{\ewhile}[2]{\texttt{while}\ {#1}\ \texttt{do}\ {#2}}
\newcommand{\eseq}[2]{#1; #2}
\newcommand{\ehole}{\square}
\newcommand{\subtyp}[2]{#1 <: #2}
\color{Ink}
\setlist[itemize]{topsep=3pt,itemsep=3pt,parsep=0pt,leftmargin=1.35em,
  label={\textcolor{Cobalt}{\large\textbullet}}}
\titleformat{\section}{\rmfamily\bfseries\large\color{Ink}}
  {\textcolor{Cobalt}{\thesection}}{0.70em}{}
\titleformat{\subsection}{\rmfamily\bfseries\normalsize\color{Ink}}
  {\textcolor{Cobalt}{\thesubsection}}{0.70em}{}
\titlespacing*{\section}{0pt}{17pt plus 2pt minus 1pt}{6pt}
\titlespacing*{\subsection}{0pt}{11pt plus 1pt minus 1pt}{4pt}
\fancypagestyle{cprime}{%
  \fancyhf{}%
  \fancyhead[L]{\rmfamily\fontsize{8}{10}\selectfont\bfseries\color{Ink}C-PRIME}%
  \fancyhead[R]{\rmfamily\fontsize{7.5}{9}\selectfont\color{Subtle}PANSci: Neuro-Symbolic Scientific Code Synthesis}%
  \fancyfoot[R]{\rmfamily\fontsize{8.5}{10}\selectfont\bfseries\color{Cobalt}\thepage}%
}
\fancypagestyle{cprimefirst}{%
  \fancyhf{}%
  \fancyfoot[L]{\rmfamily\fontsize{7.6}{9.2}\selectfont\color{Subtle}\textcopyright\ 2026 All rights reserved by the Author and C-PRIME.}%
  \fancyfoot[R]{\rmfamily\fontsize{8.5}{10}\selectfont\bfseries\color{Cobalt}\thepage}%
}
\newtcolorbox{abstractpanel}{
  enhanced,breakable,boxrule=0pt,colback=Pale,
  borderline west={2.2pt}{0pt}{Cobalt},
  sharp corners,left=13pt,right=12pt,top=11pt,bottom=10pt,
  before skip=0pt,after skip=8pt
}
\newcommand{\minilabel}[1]{{\rmfamily\fontsize{8.5}{10}\selectfont\bfseries\color{Cobalt}\MakeUppercase{#1}}}

\begin{document}
\thispagestyle{cprimefirst}

\noindent\begin{minipage}[c]{0.60\linewidth}
  \includegraphics[width=1.72in]{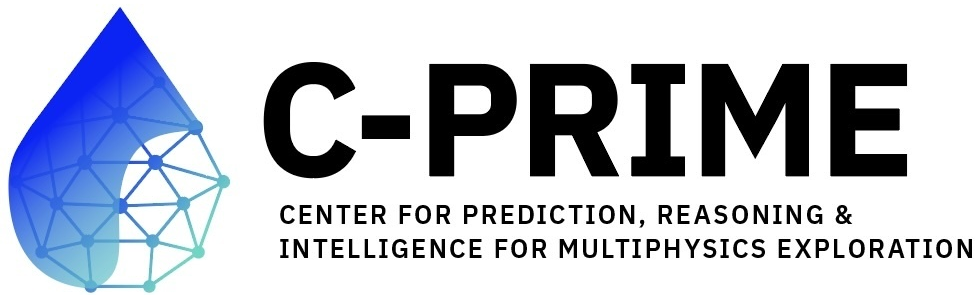}
\end{minipage}\hfill\begin{minipage}[c]{0.37\linewidth}
  \raggedleft\rmfamily\fontsize{7.6}{10.2}\selectfont
  \color{Subtle}RESEARCH SERIES\quad$\bullet$\quad \paperdate
\end{minipage}

\vspace{2pt}
\noindent\textcolor{Cobalt}{\rule{0.62in}{1.6pt}}%
\textcolor{SoftRule}{\rule{\dimexpr\linewidth-0.62in\relax}{0.8pt}}
\vspace{10pt}

{\rmfamily\bfseries\fontsize{23}{27}\selectfont\color{Ink}\papertitle\par}
\ifx\papersubtitle\empty\else
\vspace{5pt}
{\rmfamily\fontsize{9.7}{12.4}\selectfont\color{Subtle}\papersubtitle\par}
\fi
\vspace{12pt}
{\rmfamily\fontsize{9.9}{12.4}\selectfont\bfseries\color{Ink}\paperauthors\par}
\vspace{4pt}
{\rmfamily\fontsize{8.9}{12.2}\selectfont\color{Subtle}\paperaffiliations\par}
\vspace{12pt}

\begin{abstractpanel}
  \minilabel{Abstract}\par\vspace{3pt}

  Scientific program synthesis requires translating physical descriptions into executable sequences of numerical operations. A substantial part of this process involves resolving implementation choices that are constrained by the physical quantities and computational procedures involved. Here we introduce \textbf{PANSci}, a physics-aware neuro-symbolic framework that combines language-model reasoning with type-directed symbolic search. The language model proposes a program structure and alternative implementations, while symbolic synthesis resolves physically compatible arguments, evaluates candidate programs and provides execution diagnostics for subsequent repair. Across five scientific domains, PANSci more than tripled the fraction of successful runs, from 22\% to 68\%, while reducing completion-token expenditure per accepted program by 89\% under a common token budget. Across seven combustion calculations and three language models, PANSci maintained similar aggregate acceptance rates while reducing completion-token expenditure by 71–74\% under the tested budgets. Reconstructing the candidate spaces revealed that 14 of 17 unsuccessful searches exhausted all available implementations. Furthermore, in 57\% of successful runs involving multiple candidate executions, the first numerical result already satisfied all reference tests. These findings demonstrate that physical constraints and symbolic enumeration can substantially improve the efficiency of scientific program synthesis, even when numerical errors provide little guidance towards a correct implementation.

  \newcommand{\paperkeywords}{neuro-symbolic framework, program synthesis, combustion, type-directed search, numerical verification, program landscapes, physics-informed symbolic search}
  \par\vspace{8pt}
  {\color{SoftRule}\rule{\linewidth}{0.55pt}}\par\vspace{2pt}
  {\rmfamily\fontsize{8.5}{11.5}\selectfont\color{Subtle}%
    \textbf{\textcolor{Ink}{Keywords}}\quad\paperkeywords\par
    \vspace{3pt}
    \textbf{\textcolor{Ink}{Corresponding author}}\quad\papercorrespondence\par
  }
\end{abstractpanel}

\section{Introduction}\label{sec:intro}

Across scientific disciplines, numerical calculations are essential for evaluating mathematical models, investigating physical phenomena, and predicting quantities that can be compared with experimental observations \citep{nrc2012assessing}. To elicit the role of program implementation in obtaining these quantities of interest, we consider examples from reacting-flow and combustion studies.
Numerical calculations of ignition, flame propagation, detonation and extinction are routinely used to characterize reacting-flow systems and to assess the behavior of chemical kinetic models over a range of operating conditions \citep{raman2019emerging, raman2023nonidealities, vanshRAG}. Libraries such as Cantera provide thermodynamic models, reaction mechanisms, and numerical solvers for these calculations \citep{canteraToolkit}. Nevertheless, the implementation of a specified calculation requires more than selecting a solver. For instance, a pressure-continuation calculation for a counterflow diffusion flame requires the initialization of successive flame solutions from rescaled states obtained at previous pressures \citep{fiala2014nonpremixed, zhang2025high}. The sequence of operations, the objects on which they act, and the quantity extracted from the resulting solution all affect the returned numerical value. An implementation that executes without error can, therefore return an incorrect value, while one that differs from a correct implementation in a single argument can fail to execute. Thus, even when the scientific procedure is known, the construction of its software implementation remains a distinct problem. Similar difficulties have been documented in systems biology, molecular simulation, and data-driven scientific research \citep{bergmann2008comparing,schappals2017round,chen2025scienceagentbench}. Here, a comparison across five scientific libraries examines how often a specified multistep procedure can be implemented successfully. Seven combustion calculations provide the basis for a more detailed study of this construction process.

Large language models (LLMs) have been investigated as a means of generating scientific software from textual specifications. In SciCode, \citet{tian2024scicode} constructed a benchmark of scientific programming problems with expert-generated reference solutions and tests, showing the difficulty of composing implementations that require knowledge from multiple subproblems. For partial differential equations, \citet{li2026codepde} investigated inference-time generation, debugging, and refinement of numerical solvers, including their accuracy and computational efficiency. In the context of combustion, \citet{sharma2025unitphysics} used executable tests of physical primitives to constrain the generation of a numerical implementation which were further optimized using a Bayesian-style neural search by \citet{carreon2025automated}. These studies demonstrate the importance of domain information and execution-based assessment in scientific code generation. The outcome of generation is, however, commonly summarized by the fraction of tests passed, which does not indicate why an unsuccessful attempt failed. Here, the focus is on the set of alternatives expressible by a generated program description, the numerical information obtained upon executing those alternatives, and the use of this information during search and repair.

Neural program synthesis has established mechanisms for combining learned generation with explicit program structure. RobustFill generated string-transformation programs from input--output examples \citep{devlin2017robustfill}, while \citet{bunel2018grammar} incorporated grammar constraints and optimized for programs consistent with the supplied examples, accounting for the possibility of multiple acceptable implementations. Learned predictions can also guide symbolic search: DeepCoder predicted program properties to prioritize search, and probabilistic search models learned preferences over candidate constructions \citep{balog2017deepcoder,lee2018probabilistic}. These approaches motivate a division between neural proposal generation and explicit constraints on construction. For scientific-library calculations, the resulting implementation must additionally select arguments and operation sequences that produce the required numerical behavior.

Program sketching separates an implementation structure from its unspecified expressions \citep{solarlezama2013sketching}. Types and examples can constrain the completion of such programs \citep{osera2015type}, while refinement types can express behavioral specifications and decompose them into component requirements \citep{polikarpova2016refinement}. The present work develops a neuro-symbolic framework where the model provides a sketch, typed operation signatures, alternative executable mappings, and preference scores. The symbolic procedure determines compatible argument bindings from the variables in scope, and enumerates variant-and-argument combinations. Within this context, a \emph{proposal} denotes one model-generated design together with the finite set of candidate programs obtained from it. The type constraints define admissible choices within that design; numerical testing assesses their behavior. This explicit representation supports synthesis while making the available alternatives inspectable, including unexecuted candidates whose numerical outcomes remain unknown.

The dependence of program behavior on changes in source code has been studied in automated program modification and synthesis. Using the Gin framework, \citet{petke2023gin} examined transformations of Java programs that preserve test-suite acceptance and found that the proportion of such variants depends on the granularity and number of edits. In a related context, \citet{feser2023metric} introduced observational program similarity, wherein programs are grouped according to a distance defined on their observed behavior and approximate solutions are subsequently repaired. The latter approach exploits information in the difference between the desired and observed outputs. For combustion calculations, however, a change to an argument of a library call can lead to an exception instead of a numerical result, or leave the measured output unchanged even when it modifies the implementation. The utility of a distance between programs must therefore be assessed in relation to the numerical observations it represents.

Recent studies have also examined the search spaces induced by LLMs in algorithm design. Graph representations of LLM-assisted search have revealed multimodal, task-dependent fitness landscapes \citep{liu2025landscape}, while code evolution graphs relate changes in generated algorithms to their performance \citep{vanstein2025graphs}. Trajectory analysis has further associated effective evolutionary search with incremental improvement and localization in a semantic representation \citep{zhang2026optimizer}. For the combustion calculations considered here, the objective is agreement with a prescribed numerical procedure. A \emph{solution island} denotes a localized region of accepted programs in a specified code representation. The shared solution-island hypothesis examined in this work is that repairs approach a common region containing accepted implementations from other runs. Numerical and exception histories provide complementary measures of whether changes in source representation accompany progress toward acceptance.

The issue is the relationship between the adequacy of a proposal, the ordering of its candidates, the numerical feedback returned during execution, and the effect of repair. An adequate proposal may place an accepted program beyond the available search budget. Conversely, an unsuccessful search may exhaust every implementation permitted by the proposal, requiring a change to the design itself. Even when accepted programs occur early, the intervening numerical discrepancies need not indicate which implementation choice should change. These cases call for different responses: increasing a search budget, changing the order, supplying different feedback, or repairing the proposal. The executable information provided during generation also affects which alternatives can be expressed and how much implementation work remains for the model.

The objective of this work is to develop a type-directed neuro-symbolic framework, in which types encapsulate the physical meaning of each quantity, for scientific-library program synthesis and use its explicit candidate spaces to examine how implementation choices and numerical behavior relate to discovery and repair. In the detailed combustion study, seven Cantera calculations are studied with three language models, with direct generation of complete Python programs used as the neural baseline. The framework supplies both the mechanism for constructing candidates and the representation needed to distinguish proposal exhaustion from incomplete search, assemble numerical-error atlases, and compare repair trajectories. Controlled changes in documentation and supplied implementation information examine the roles of the framework's components. 

Section~\ref{sec:questions} states the research contributions and questions. Section~\ref{sec:methods} presents the synthesis procedure, and Section~\ref{sec:design} defines the experiments and analyses. Section~\ref{sec:results} opens with the five-domain comparison and then proceeds from candidate-space coverage and numerical landscapes to repair and implementation information, followed by acceptance and completion-token expenditure. Sections~\ref{sec:discussion} and~\ref{sec:conclusion} discuss the implications and summarize the findings.

\section{Research contributions and questions}\label{sec:questions}

The first contribution is a type-directed neuro-symbolic framework for constructing and examining scientific-library programs. Model-generated sketches, typed operations, executable implementation variants, and preference scores are integrated with deterministic argument completion, candidate enumeration, numerical testing, and design repair. Each design defines a finite family of implementations whose candidate choices can be reconstructed and whose recorded execution results can be traced. The framework therefore provides the methodological basis for both program discovery and the subsequent analysis of candidate-space coverage, numerical landscapes, and repair trajectories.

The second contribution is an empirical distinction between the adequacy of a model-generated proposal and the discovery of an accepted implementation within it. Reconstruction of the finite candidate sets establishes whether an unsuccessful run exhausted its proposals or left candidates unvisited. 
Positions of the accepted programs are also compared under alternative orderings of the same candidate sets, providing a retrospective account of where the selected endpoints occur.

The third contribution is the joint characterization of candidate ordering, numerical behavior, and source-code changes during repair. The numerical-error atlas, direct error traces, and an explicitly enumerated argument-choice example show that numerical feedback often differentiates the executed implementations weakly: exceptions prevent a numerical comparison, and multiple returning candidates can share the same error. In the pressure-continuation case, removal of a specific implementation failure accompanies successful repair, while distance to other runs' accepted programs does not consistently decrease.

The fourth contribution is an experimental examination of the information supplied to realize scientific-library calculations. Documentation interventions and controlled program descriptions distinguish the effects of abstract structure, specified arguments, and executable library mappings. The mappings are associated with the most consistent reduction in reasoning-token counts among uncensored responses. A comparison across five scientific domains examines the implementation of multistep procedures with a common language model. Acceptance and completion-token measurements quantify the practical outcome of the complete procedures under the tested budgets. Together, these analyses characterize the construction of accepted combustion programs through an explicit representation of the alternatives available to search.

The following questions organize the experiments and results:
\begin{list}{}{\setlength{\leftmargin}{3.1em}\setlength{\labelwidth}{2.7em}\setlength{\labelsep}{0.4em}\setlength{\itemsep}{0.4em}\setlength{\parsep}{0pt}}
    \item[\textbf{RQ1.}] How do candidate-space coverage and model-derived ordering affect discovery of an accepted program?
    \item[\textbf{RQ2.}] How much numerical information differentiates candidates, and what solution-region structure is visible in their code representations?
    \item[\textbf{RQ3.}] How do numerical outcomes, code geometry, and implementation failures change during repair?
    \item[\textbf{RQ4.}] How do documentation, typed specifications, resolved arguments, and executable mappings affect generation?
    \item[\textbf{RQ5.}] What acceptance outcomes and completion-token expenditure result under the tested budgets?
\end{list}

\section{Type-directed neuro-symbolic synthesis}\label{sec:methods}

\subsection{Framework overview}\label{sec:synthesis-workflow}

PANSci separates neural design generation, symbolic program construction, and numerical assessment. The neural stage specifies a family of possible implementations through a typed sketch and executable library mappings. The symbolic stage uses declared signatures and the variables in scope to determine admissible argument bindings, translates combinations into Python, and executes them in the order defined by the variant scores and enumerator. Numerical diagnostics are returned to the model when the design requires repair. Program sketching, type-directed construction, and learned search guidance provide the methodological foundations \citep{solarlezama2013sketching,osera2015type,balog2017deepcoder,lee2018probabilistic}; their implementation together with model-generated Cantera mappings defines the framework studied here. The following subsections specify the language and typing rules, candidate enumeration, and numerical evaluation and repair.

\begin{figure}[!htbp]
\centering
\includegraphics[width=0.69\linewidth]{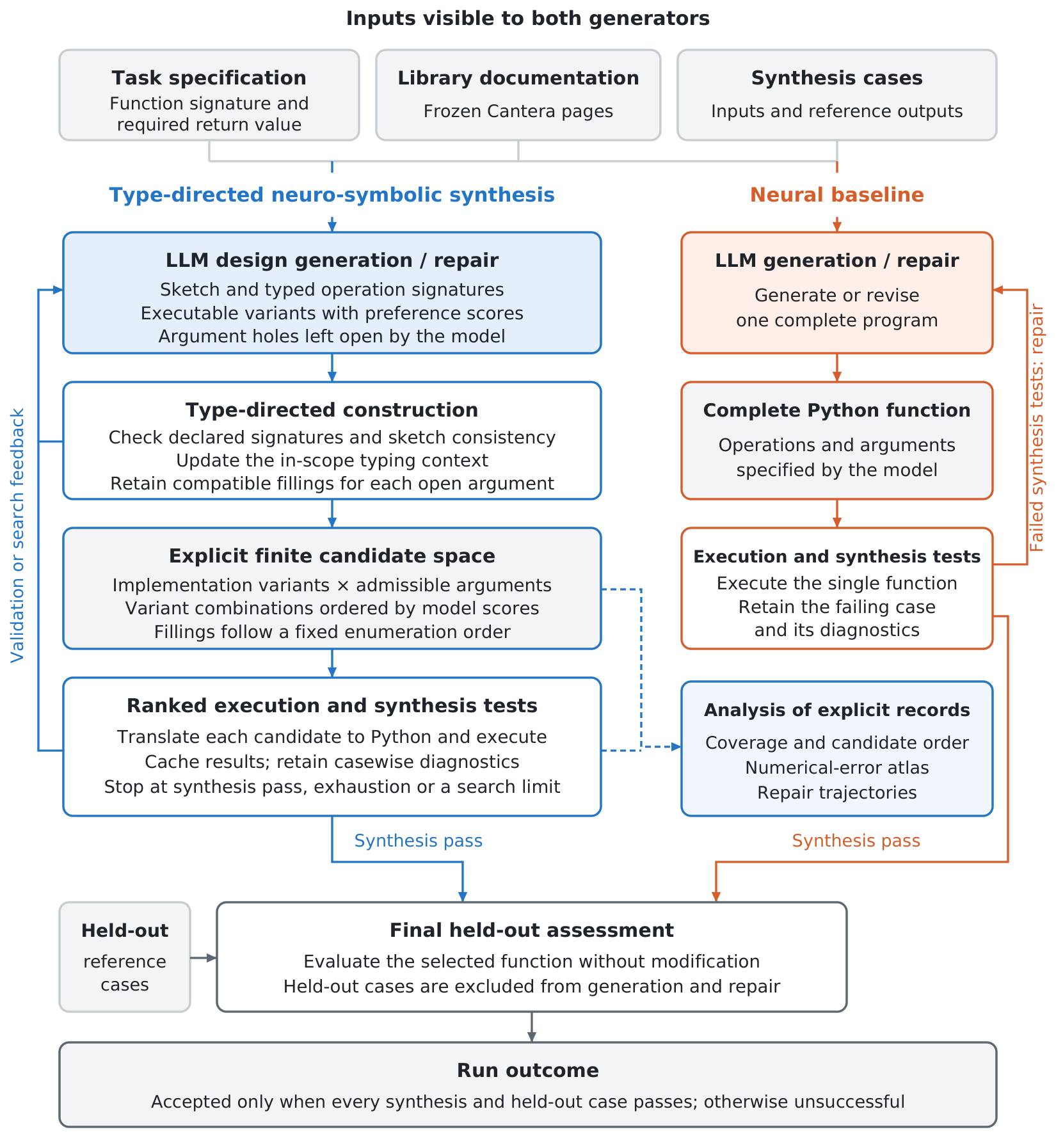}
\caption{PANSci with type-directed neuro-symbolic synthesis and the neural baseline. Both procedures receive the same task information and synthesis cases. In the neuro-symbolic framework, model-generated designs specify sketches, typed operations, executable variants, and preference scores; deterministic completion and enumeration expose the candidate choices before numerical testing. Synthesis-case outcomes guide design repair or complete-program revision. Held-out cases are used only to assess the selected program, with acceptance requiring every synthesis and held-out case to pass. The explicit designs and execution records support the candidate-space, numerical-atlas, and repair analyses. Search limits and model-request budgets are specified in Sections~\ref{sec:method-repair} and~\ref{sec:design}.}
\label{fig:chain_concept}
\end{figure}

Figure~\ref{fig:chain_concept} shows this separation and the neural baseline. Both procedures receive the task description, function signature, required return value, library documentation, and synthesis cases. The neural baseline generates one complete Python function per model request, executes it, and uses the failing synthesis case and diagnostics to request a revised program. The neuro-symbolic procedure can construct several implementations from a single design before requesting another model response. For both procedures, the selected function is assessed on held-out cases after synthesis; these cases are excluded from model inputs, candidate selection, and repair feedback.

In neuro-symbolic synthesis, the model generates a \emph{design} comprising a program sketch, a library of typed operations, and one or more alternative implementations, referred to as \emph{variants}, for each operation. The sketch specifies the sequence of calls and can include a bounded loop. Each variant maps an operation to executable Python statements and carries a numerical preference supplied by the model. For the flame-speed calculation, for instance, a variant of \texttt{makeFreeFlame} constructs the flame using \texttt{ct.FreeFlame(gas, width=width)}, while a variant of \texttt{flameSpeed} returns \texttt{flame.velocity[0]}. A single design can therefore yield several executable functions through the choice of variants and the assignment of arguments to their calls.

In the principal comparison (comprising all three LLMs), the design and repair prompts instruct the model to leave an argument unspecified whenever two or more variables in scope have the required type. Such a position is called a \emph{hole}. Only positions left open by the model are enumerated. An explicitly supplied argument remains fixed for that design. A neuro-symbolic round consists of one design and the search over its completions. Thus, several candidate assignments can be executed without an intervening call to the model.

\subsection{Type-directed program construction}
\subsubsection{Core language}
An imperative language is used to compose library components, with syntax shown in~\Cref{fig:lang-def}.
Expressions and statements, jointly denoted by $e$, comprise variables $x$, method applications $f(e_1, \ldots, e_n)$, assignments, conditionals, loops, and sequential composition.
This language also allows holes $\ehole$ to represent missing expressions.
Programs compose these expressions and statements; literals and primitive arithmetic and comparison operators use their usual typing rules.
Programs with holes are called \emph{sketches}~\citep{solarlezama2013sketching}, and an example is shown in \Cref{fig:synthesis-example}.

Types $t$ include domain types $o$ such as \texttt{Pressure} and \texttt{Temperature} to indicate physical meanings of variables, and primitive types $p$ such as \texttt{Int} and \texttt{Float} as a fallback.
Component signatures use these domain and primitive types, together with function types $t_1 \to t_2$.
A component library $\lib$ maps method names to their signatures, and a typing context $\ctx$ binds variables to their types.

The type system is monomorphic and permits subtyping.
The judgment $\tinfer{\lib;\ctx}{e}{t}$ infers a type $t$ for a statement $e$, and $\subtyp{s}{t}$ denotes that $s$ is a subtype of $t$.
\Cref{fig:type-checking} presents the typing rules for this language.
Rule \textsc{T-Var} retrieves a variable's type from the typing context $\ctx$.
Rule \textsc{T-App} infers the type $s_i$ for each argument $e_i$ and checks that $s_i$ is a subtype of the corresponding parameter type $t_i$ in the method signature, and assigns the application its result type.
Sequential composition (\textsc{T-Seq}, \textsc{T-Seq-Assign}) takes the type of its second statement; an assignment preceding that statement extends the typing context with the inferred type of the assigned expression.
Rules \textsc{T-If} and \textsc{T-While} require Boolean guards and well-typed bodies.
Rule \textsc{T-Hole} illustrates that holes acquire expected types from their argument positions, which constrains the expressions that may replace them during sketch completion.

\begin{figure}[t]
    \centering
    \[
\begin{array}{rc@{\quad}ll}
o &:=& \texttt{Pressure} \mid \texttt{Temperature} \mid \cdots & \text{Domain Types} \\
p &:=& \texttt{Float} \mid \texttt{Int} \mid \cdots & \text{Primitive Types}\\
f &:=& \texttt{createSolution} \mid \texttt{initializeSolver} \mid \cdots & \text{Method Names} \\
e &:=& x \mid f(e, e, \ldots, e) \mid x = e \mid \eif{e}{e} \mid \ewhile{e}{e} \mid \eseq{e}{e} \mid \ehole & \text{Statements}\\
t &:=& o \mid p \mid t \rightarrow t & \text{Component Types} \\
\Gamma &:=& \cdot \mid x: t, \Gamma & \text{Typing Context} \\
\Lambda &:=& \cdot \mid f: t, \Lambda & \text{Component Library}
\end{array}
\]
    \caption{Core syntax, types, and environments of the sketch language. $\Gamma$ binds variables to types; $\Lambda$ binds library operations to their signatures. Literal values and primitive operators are omitted for compactness.}
    \label{fig:lang-def}
\end{figure}

\begin{figure}[!htb]
    \centering
    \[
    \mbox{
    \inference[T-Var]{x:t \in \ctx & x \text{ is var}}{\tinfer{\lib;\ctx}{x}{t}}
    }
    \hspace{2em}
    \mbox{
    \inference[T-Hole]{f: t_1 \to t_2 \to \cdots \to t_n \to t \in \lib & e_i = \ehole_i}{\tinfer{\lib;\ctx}{\ehole_i}{t_i}}
    }
    \]
    \[
    \mbox{
    \inference[T-App]{f: t_1 \to t_2 \to \cdots \to t_n \to t \in \lib & \forall i\in\{1,\ldots,n\}.\ \tinfer{\lib;\ctx}{e_i}{s_i}\ \land\ \subtyp{s_i}{t_i}}{\tinfer{\lib;\ctx}{f(e_1, e_2, \ldots, e_n)}{t}}
    }
    \]
    \[
    \mbox{
    \inference[T-Seq]{\tinfer{\lib;\ctx}{e_1}{t_1} & \tinfer{\lib;\ctx}{e_2}{t}}{\tinfer{\lib;\ctx}{\eseq{e_1}{e_2}}{t}}
    }
    \hspace{1em}
    \mbox{
    \inference[T-Seq-Assign]{\tinfer{\lib;\ctx}{e_1}{t_1} & \tinfer{\lib;x: t_1, \ctx}{e_2}{t}}{\tinfer{\lib;\ctx}{\eseq{x=e_1}{e_2}}{t}}
    }
    \]
    \[
    \mbox{
    \inference[T-If]{\tinfer{\lib;\ctx}{e_1}{\texttt{Bool}} & \tinfer{\lib;\ctx}{e_2}{t}}{\tinfer{\lib;\ctx}{\eif{e_1}{e_2}}{t}}
    }
    \hspace{2em}
    \mbox{
    \inference[T-While]{\tinfer{\lib;\ctx}{e_1}{\texttt{Bool}} & \tinfer{\lib;\ctx}{e_2}{t}}{\tinfer{\lib;\ctx}{\ewhile{e_1}{e_2}}{t}}
    }
    \]
    \caption{Type inference rules for the domain-specific language.}
    \label{fig:type-checking}
\end{figure}

\subsubsection{Program synthesis guided by types}
The synthesis problem has three inputs: a sketch $S$, a component library $\lib$, and an initial typing context $\ctx$; the solution is a completed program $P$. The synthesizer traverses the sketch $S$ in program order, starting with the component library $\lib$ and the typing context $\ctx_0$ of the function inputs. Let $\ctx^{(j)}$ denote the context at hole $\ehole_j$ and $t_j$ its expected type. The set of admissible fillings is 
\begin{equation} H_j = \bigl\{ x \,\big|\, (x:\tau)\in\ctx^{(j)},\ \subtyp{\tau}{t_j} \bigr\}. \label{eq:method-fillings} \end{equation} 
Here, $\tau$ is the declared type of $x$. A singleton $H_j$ fixes the argument uniquely. If several variables satisfy the constraint, each is retained as a possible argument. An empty $H_j$ precludes completion of the sketch with the available variables.

This construction restricts an argument by its declared type and its availability at the call site. Variables with the same type can nevertheless represent different physical states, and primitive types can leave several quantities admissible. The typing judgments concern the sketch and component signatures; the behavior of generated Python mappings and the numerical adequacy of their library calls are assessed through interface checks and execution. Consequently, type-compatible construction and numerical acceptance are separate stages of the framework.

For example, \Cref{fig:synthesis-example} shows three argument holes in a library call and a fourth hole in a conditional guard.
The library has two components: \texttt{createSolution}, a nullary method that creates a \texttt{Solution} object, and \texttt{initializeSolver}, which initializes a solution object at the specified temperature and pressure.
The initial typing context $\ctx_0$ contains the input variables $ip$, $it$, and $r$, corresponding to the pressure, temperature, and equivalence ratio, respectively.
The synthesizer traverses the sketch statement by statement.
For the first statement, rule \textsc{T-Seq-Assign} is applied, and $\ctx_0$ is extended by binding $x_1$ to the return type \texttt{Solution} of \texttt{createSolution}, producing $\ctx_1$.
For the second statement, rule \textsc{T-Hole} determines the expected type of each hole from the signature of \texttt{initializeSolver}.
The synthesizer then searches $\ctx_1$ for variables whose types satisfy the corresponding argument subtyping constraints imposed by \textsc{T-App}.
For example, $\ehole_1$ expects a \texttt{Solution}, making $x_1$ its only candidate in $\ctx_1$.
Similarly, $\ehole_2$ expects a \texttt{Temperature}, for which $it$ is the only candidate.
The variable $r:\mathtt{Float}$ is excluded from this hole: $\mathtt{Temperature}$ is a subtype of $\mathtt{Float}$, whereas the hole requires a subtype of $\mathtt{Temperature}$.
These choices produce the completed call $\mathtt{initializeSolver}(x_1, it, ip)$ shown at the bottom of the figure.
The call returns a \texttt{Solution}, and binding its result to $x_2$ extends the context to $\ctx_2$.
In contrast to $\ehole_2$, hole $\ehole_4$ expects a \texttt{Float}, so $ip$, $it$, and $r$ are all valid candidates: the types of $ip$ and $it$, namely \texttt{Pressure} and \texttt{Temperature}, are subtypes of \texttt{Float}, while $r$ has type \texttt{Float}.

\begin{figure}[!ht]
    \centering
    \begin{align*}
        \lib :=&\ \texttt{createSolution}: \texttt{Solution}, \\
        &\ \texttt{initializeSolver}: \texttt{Solution}\to\texttt{Temperature}\to\texttt{Pressure}\to\texttt{Solution} \\[1em]
        &\hspace{-3em}\boxed{
        \begin{aligned}
        \textcolor{blue}{\ctx_0 :=}&\ \textcolor{blue}{ip: \texttt{Pressure}, it: \texttt{Temperature}, r: \texttt{Float}} \\
        x_1 =&\ \texttt{createSolution}()\\
        \textcolor{blue}{\ctx_1 :=}&\ \textcolor{orange}{x_1: \texttt{Solution},}\textcolor{blue}{\ ip: \texttt{Pressure}, it: \texttt{Temperature}, r: \texttt{Float}} \\
        x_2 =&\ \texttt{initializeSolver}(\ehole_1\textcolor{teal}{:\texttt{Solution}}, \ehole_2\textcolor{teal}{:\texttt{Temperature}}, \ehole_3\textcolor{teal}{:\texttt{Pressure}})\\
        \textcolor{blue}{\ctx_2 :=}&\ \textcolor{orange}{x_2: \texttt{Solution},}\textcolor{blue}{\ x_1: \texttt{Solution}, ip: \texttt{Pressure}, it: \texttt{Temperature}, r: \texttt{Float}}\\
        \texttt{if}(\ \ &\ehole_4\textcolor{teal}{:\texttt{Float}} > 1.0\ \ )\{\\
        &\texttt{// do something}\\
        \}&
        \end{aligned}
        }\\
        &\Big\Downarrow\quad \text{completion of the call arguments}\\
        &\hspace{-3em}\boxed{
        \begin{aligned}
        x_1 =&\ \texttt{createSolution}()\\
        x_2 =&\ \texttt{initializeSolver}(x_1, it, ip)\\
        \texttt{if}(\ \ &\ehole_4\textcolor{teal}{:\texttt{Float}} > 1.0\ \ )\{\\
        &\texttt{// do something}\\
        \}&
        \end{aligned}
        }
    \end{align*}
    \caption{Type-directed completion of the three call arguments. Contexts are shown in blue, newly bound variables in orange, and expected hole types beside each hole. The fourth hole remains open because three in-scope variables satisfy its type; the enumerator evaluates these alternatives separately.}
    \label{fig:synthesis-example}
\end{figure}

\subsection{Enumeration of executable programs}\label{sec:method-enumeration}

Before enumeration, the design is checked for consistency with the declared signatures and the installed Cantera interface. To type-check the sketch, the validator temporarily fills each hole with the most recently bound compatible variable. This choice is used only for validation. The search retains all admissible fillings in Eq.~\eqref{eq:method-fillings}.

For a design $s$ containing $m$ operations and $q$ holes, let $V_i$ denote the variants of operation $i$. The enumerator selects one variant $v_i$ for each operation and one variable $h_j$ for each hole. The corresponding Python program $P(s,v,h)$ is obtained by substituting the selected arguments and translating each operation using its selected implementation. Since the variants of an operation share a signature, the admissible argument sets are fixed for the design. The number of candidate entries is therefore \begin{equation} N(s) = \left(\prod_{i=1}^{m} |V_i|\right) \left(\prod_{j=1}^{q} |H_j|\right). \label{eq:method-space-size} \end{equation} For a sketch with no holes, the second product is unity. Different choices can produce identical source text, so $N(s)$ counts each combination separately.

Let $\pi_i(v_i)$ denote the preference assigned by the model to variant $v_i$. Combinations are visited in decreasing order of the score \begin{equation} w_s(v)=\prod_{i=1}^{m}\pi_i(v_i). \label{eq:method-variant-score} \end{equation} Ties retain the order in which the variants were listed. For each combination, the enumerator traverses the Cartesian product of the $H_j$ in a fixed order. All argument assignments for a given combination therefore have the same score. For example, the reactant and product gas objects in a counterflow premixed flame can both satisfy the type required by an equilibration operation. The choice of argument determines which gas object is brought to equilibrium. Its effect on the computed flame temperature can be assessed by executing the two programs.

Within a round, the order of subsequent candidates is independent of the values returned by preceding programs. Consequently, the full order can be reconstructed even when the search terminates early.

The same representation supports the analyses in Section~\ref{sec:results}. The design determines the candidate-space size and order, while each visited entry records its variant choices, argument bindings, and execution outcome. Reconstruction can therefore distinguish exhausted designs from designs stopped before all entries were visited. Numerical and exception records attach observed behavior to these choices, and successive repaired designs define the trajectories compared in the atlas and solution-island analysis. Reconstruction exposes the unvisited alternatives without assigning them unmeasured numerical outcomes.

\subsection{Numerical evaluation and design repair}\label{sec:method-repair}

\begin{figure}[!ht]
\centering
\includegraphics[width=0.92\linewidth]{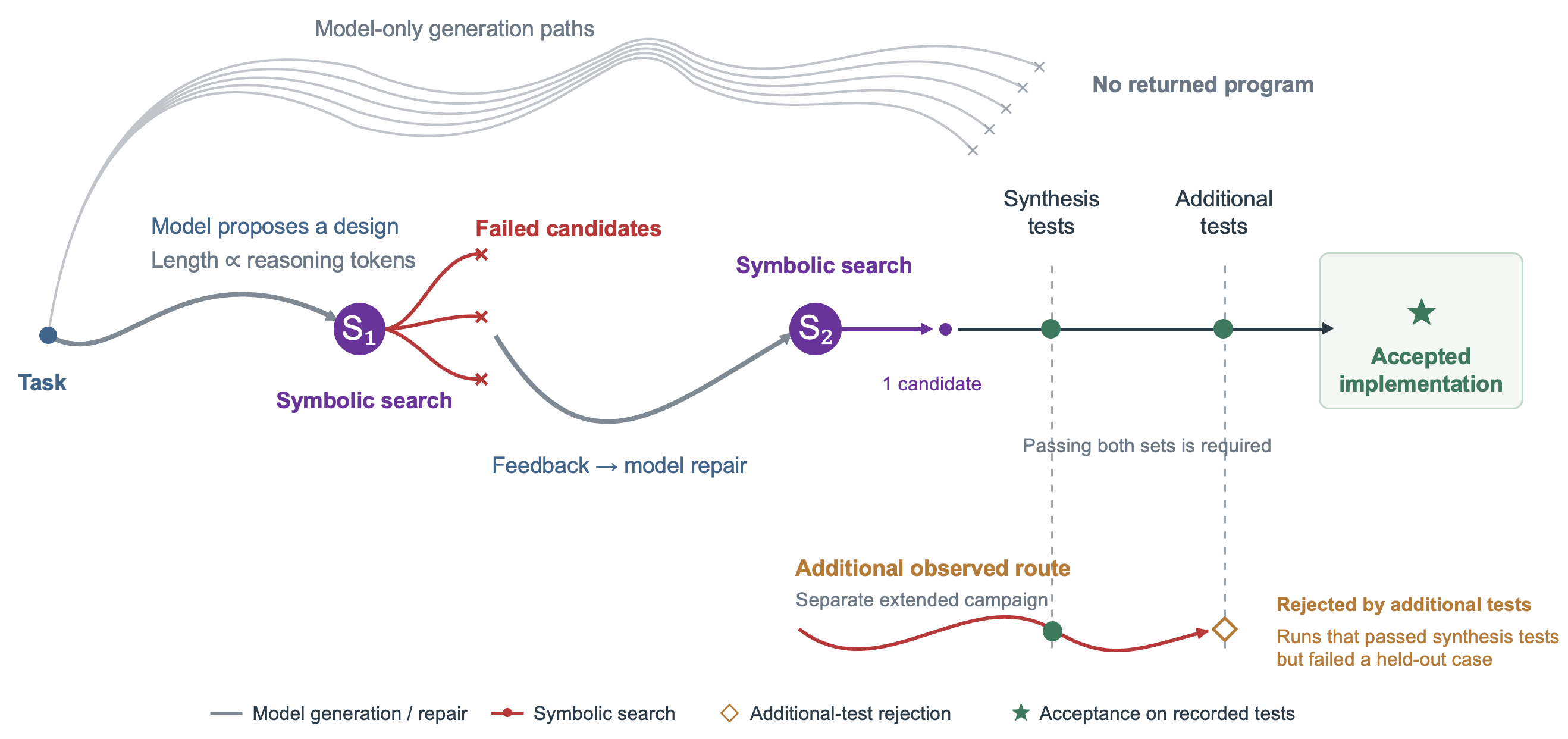}
\caption{Neural generation, symbolic search, and staged verification. Grey paths represent model generation and repair; red paths represent symbolic search over candidate implementations. In the illustrated trajectory, the initial design produces three candidates that fail execution. Feedback prompts a repair, after which one candidate passes both synthesis and additional held-out tests. The upper paths show unsuccessful neural runs, while the lower route illustrates separately observed cases that pass synthesis tests but fail additional tests. Acceptance therefore requires both test stages.}
\label{fig:chain_concept_abs}
\end{figure}

Each neuro-symbolic round searches the admissible completions of one design without an intervening model request. In the neural baseline, each request attempts to generate one complete program for execution. Both procedures use synthesis-case outcomes to determine whether revision is required (shown in Figure~\ref{fig:chain_concept_abs}). The checker compares the value returned by each candidate with the reference value for the corresponding synthesis case (Section~\ref{sec:design}). Previously computed results are reused when a candidate is found in the cache. If the relative error on the first case exceeds $5\%$, evaluation of the remaining cases for that candidate is omitted. This screening step limits the number of Cantera solves. A candidate retained after screening must still satisfy the numerical acceptance criterion on every synthesis case. An exception is recorded separately from a discrepancy between a computed and a reference value.

Within a round, the search stops when a candidate passes all synthesis cases or when all combinations have been visited. Each search is limited to 200 candidate visits or $600\,\mathrm{s}$, whichever is reached first. If no candidate passes and another repair request is permitted within the run-level limits, the programs supplied as repair examples are ranked first by the number of cases passed. Ties are resolved in favor of the smaller mean relative error when this quantity is available. The model receives up to three of these programs with their variant choices, argument assignments, and casewise diagnostics. The feedback also includes counts of exceptions grouped by type, available signatures of the relevant library calls, and the reason for terminating the search.

The model uses this feedback to revise the sketch, implementation variants, or specified arguments. Each repaired design is validated, and its admissible fillings and candidate order are recomputed. The resulting proposal defines a new round of symbolic search. The model-request allocations and run-level limits for both procedures are specified in Section~\ref{sec:configurations}.

In both procedures, only the synthesis cases are used to select candidates and provide feedback. The selected function is then evaluated without modification on the held-out cases. A run is accepted only if that function passes every case in both sets.

\section{Experimental study}\label{sec:design}

\subsection{Scientific tasks, reference procedures, and experimental configurations}\label{sec:configurations}
In the combustion study, each task specifies a scientific procedure to be implemented as a Python function using Cantera. The seven functions return scalar quantities (Table~\ref{tab:tasks}). Five concern hydrogen--oxygen combustion: ignition delay, laminar flame speed, peak temperatures of diffusion and counterflow-premixed flames, and the last burning strain rate in a sequence of counterflow calculations. Two additional tasks examine shock-tube species prediction and pressure continuation of a diffusion flame. Pressure continuation requires successive solves initialized from the preceding pressure-scaled solution \citep{canteraBatchExample,fiala2014nonpremixed}; the shock-tube task returns an interpolated species mole fraction from a reactor history \citep{canteraShockExample,alzueta2023co}. In the figures, \emph{batch diffusion} denotes pressure continuation and \emph{free flame} denotes laminar flame speed. The labels OOD1 and OOD2 identify shock-tube species prediction and pressure continuation, respectively; they are retained task identifiers and do not define an out-of-distribution comparison. The figure labels \emph{verified} and \emph{purely neural} denote test acceptance and the neural baseline, respectively.

\begin{table}[htbp]
\centering

\caption{Tasks, reference outputs, and numbers of synthesis and held-out cases. Reference values were generated by independently executed reference implementations.}
\label{tab:tasks}
\rmfamily\fontsize{8.8}{11.7}\selectfont
\renewcommand{\arraystretch}{1.34}
\begin{tabularx}{\linewidth}{@{}p{3.2cm}Xrr@{}}
\toprule
\textbf{Task} & \textbf{Scalar returned by the candidate} & \textbf{Synthesis} & \textbf{Held-out} \\
\midrule
Ignition delay & Time of maximum rate of reactor temperature rise & 12 & 4 \\
Shock-tube species & Species mole fraction interpolated at a requested time & 12 & 4 \\
Laminar flame speed & Unburned-gas inlet velocity of a converged free flame & 4 & 2 \\
Diffusion flame & Maximum temperature of a counterflow diffusion flame & 4 & 2 \\
Counterflow premixed & Maximum temperature of a premixed counterflow flame & 4 & 2 \\
Extinction strain & Strain rate of the last burning counterflow solution & 4 & 2 \\
Pressure continuation & Maximum temperature after a series of pressure-scaled flame solves & 4 & 4 \\
\bottomrule
\end{tabularx}
\end{table}

Both procedures receive the same task description and a fixed, task-specific set of Cantera documentation pages, except in experiments that explicitly vary the documentation. Three pages are provided for the counterflow premixed flame and extinction strain rate tasks, and eight for ignition delay, laminar flame speed, counterflow diffusion flame, shock-tube species prediction, and pressure continuation (batch diffusion). The same execution environment and reference-case split are used for both procedures. A case passes if the computed value $a$ and reference value $e$ satisfy $|a-e|\leq 10^{-8}$ or $|a-e|\leq 10^{-6}|e|$. The absolute tolerance accommodates reference values near zero. An \emph{accepted program} is a function that passes every synthesis case and every held-out case. The held-out cases are evaluated after candidate selection. Plotted relative error is a diagnostic quantity; the checker uses the combined absolute and relative rule. 

A \emph{run} comprises the initial generation and its permitted repairs. An \emph{accepted endpoint} is the accepted program retained at the end of a run. In neuro-symbolic synthesis, the proposal that yields this program is termed the \emph{successful proposal}. A neuro-symbolic \emph{round} consists of one proposal and the search over its candidates; a neural-baseline round produces one complete program. A \emph{candidate entry} is one enumerated variant-and-argument combination, so different entries can yield identical Python source. An \emph{experimental configuration} fixes the procedure, model, documentation, hole policy, and budget across the specified tasks. Candidate counts use \emph{executed entries} for programs submitted to the checker, including those that raise an exception.

The principal comparison uses DeepSeek-V4-Flash, Qwen3.8-27B, and GLM5.3-Flash \citep{deepseek2026v4,qwen2026qwen38,zai2026glm53}. The abbreviated labels DeepSeek, Qwen, and GLM refer to these models, respectively. Each model configuration uses its named model for generation and repair in both the neuro-symbolic procedure and the neural baseline. Each principal model--procedure configuration has ten runs per task, or 70 runs in total. 

In the principal comparison, neuro-symbolic synthesis permits one design request with a completion-token limit of $65{,}536$ and up to four repair requests with a limit of $32{,}768$ each. The nominal allocation is therefore $65{,}536+4(32{,}768)=196{,}608$ completion tokens per run. The neural baseline permits up to ten requests at $65{,}536$ tokens each, giving a nominal allocation of $655{,}360$ tokens per run. An additional three-round GLM baseline has the same nominal allocation of $196{,}608$ tokens as the neuro-symbolic procedure. This control matches the total scheduled completion-token allowance, while the number of requests and their individual limits remain different.

The configured allocations are distinguished from observed expenditure. Runs can terminate before using all permitted requests, whereas retries can increase usage beyond the nominal allocation. A neuro-symbolic run also has a $3{,}600\,\mathrm{s}$ wall-clock limit; the within-round candidate and execution-time limits are specified in Section~\ref{sec:method-repair}.

\begin{table}[htbp]
\centering
\caption{Experimental groups and analytical subsets. Reconstruction and pressure-continuation analyses use subsets of the principal comparison. The separate scaffolding requests are excluded from the total number of runs.}
\label{tab:cohorts}
\rmfamily\fontsize{8.8}{11.7}\selectfont
\renewcommand{\arraystretch}{1.34}
\begin{tabularx}{\linewidth}{@{}Xrr@{}}
\toprule
\textbf{Experimental group} & \textbf{Runs} & \textbf{Accepted} \\
\midrule
Combustion study, all configurations (26) & 943 & 688 \\
Principal real-documentation comparison (7 configurations) & 490 & 398 \\
Neuro-symbolic configurations in the principal comparison & 210 & 173 \\
Runs with reconstructed search records & 190 & 173 \\
DeepSeek pressure-continuation case study & 6 & 4 \\
\bottomrule
\end{tabularx}
\end{table}

Table~\ref{tab:cohorts} distinguishes the full combustion experiment set from the analytical subsets. Additional experiments vary documentation, the requirement to leave argument holes, the repair budget, or the per-request completion limit. These settings are reported separately; the principal comparison is used for the three-model analysis of acceptance and expenditure.

\paragraph{Multi-Domain comparison.}
A separate experiment used GLM5.3-Flash for ten runs of each procedure on each task from different scientific domains listed in Table~\ref{tab:domains}. Similar to Cantera pressure continuation (OOD2), the four additional tasks require intermediate results from one calculation to be used in subsequent operations. These tasks were drawn from examples in PyBaMM \citep{sulzer2021pybamm}, ASE \citep{larsen2017ase}, PySCF \citep{sun2018pyscf}, and COBRApy \citep{ebrahim2013cobra}. Both procedures received the same physical specification and reference documentation for each task. The four new tasks used 12 synthesis and four held-out cases each. The Cantera rerun retained the original four synthesis cases, four held-out cases, and eight documentation pages. The same final acceptance criterion applied throughout.

Both procedures had up to ten rounds and a ceiling of 655,360 completion tokens per run. A neuro-symbolic call truncated at 65,536 tokens could be retried once at 131,072 within the shared ceiling. Direct generation had no such retry. Neuro-symbolic synthesis checked a two-hour limit before each round. Applying the same round-start criterion retrospectively to the neural baseline left acceptance unchanged. The 100 runs are separate from Table~\ref{tab:cohorts} and all three-model totals.

\subsection{Reconstruction of candidate spaces and ordering}\label{sec:reconstruction}
For a design $s$, let $v$ select its implementation variants and $h$ assign compatible variables to its argument holes. The finite candidate space $\mathcal{C}(s)=\{(v,h,P(s,v,h))\}$ contains the entries produced by the enumerator in Section~\ref{sec:method-enumeration}, indexed by their variant and argument choices even when the resulting Python sources coincide. Both visited and unvisited entries are reconstructed, and the regenerated source text and order are checked against the execution records. The accepted subset $\mathcal{A}(s)\subseteq\mathcal{C}(s)$ determines proposal adequacy: a proposal is adequate when $\mathcal{A}(s)\ne\varnothing$. Discovery additionally requires reaching a member of this subset within the search limits. Acceptance is known for executed entries; unexecuted entries have unknown outcomes. Exhaustion without acceptance establishes that the proposal's permitted completions are insufficient under the evaluation protocol.

For each accepted run, the first accepted program and its position $r$ in the successful proposal of size $N$ are identified. The position of this same program is compared under the model-score order, the original variant-list order, and uniform random ordering. Its normalized rank is $r/N$, with uniform-order expectation $(N+1)/(2N)$; its expected absolute position is $(N+1)/2$. One-sided Monte Carlo and sign comparisons summarize the endpoint positions and changes from list to score ordering, respectively. These comparisons are conditioned on the endpoints selected by the original search. If a proposal contains $K$ acceptable programs, the untruncated expected first-acceptance position under random ordering is $(N+1)/(K+1)$; $K$ is unknown for unexecuted candidates. The endpoint comparison therefore describes retrospective placement rather than an estimate of the change in executions required to find any acceptable program.

For exhausted rounds containing both numerical returns and exceptions, feasibility discrimination by the model score is summarized as the probability that a returning candidate has a higher score than a raising candidate, with ties counted as one-half. Outcome labels are permuted within rounds for the reference comparison. Rounds varying both implementation variants and argument assignments support a separate decomposition of feasibility variation along those two axes.

\subsection{Numerical behavior and code representation}\label{sec:geometry}
Executions are classified as \emph{raised} when they produce no numerical result, \emph{numerically wrong} when the returned values fail the checker, and \emph{accepted} when they pass. For a program returning numbers, the error statistic is the maximum relative discrepancy over the cases evaluated before termination. Early failure can shorten this set of cases, so the errors characterize the feedback returned by the evaluation protocol. Exception categories are retained separately, and distinct scalar error values are counted within each eligible round.

Executable source is encoded with pretrained UniXcoder \citep{guo2022unixcoder}, pooling token representations into length-normalized 768-dimensional vectors and using overlapping windows for long sources. Cosine distance measures proximity in this representation; principal component analysis (PCA) provides the two-dimensional display coordinates. Enumeration ranks and measured errors are placed in the same within-proposal coordinates for visualization. Spatial autocorrelation is measured with Moran's $I$ and compared with permuted value assignments. For the order-field analysis, the largest successful proposal from each model–task combination is identified by its reconstructed candidate count, and the eight largest of these proposals (864–7,200 candidate entries) are retained. The numerical-error analysis uses rounds with at least 20 numerical returns and more than one error value. A separate association analysis ranks order and error within rounds having at least four finite errors and more than one distinct error value, then pools the within-round ranks.

The numerical-error atlas for the combustion study includes task--model groups with at least 200 executed entries. Display heights are $\log_{10}$ relative errors clipped to $[10^{-9},1]$, with raised executions placed at the upper cap. Gaussian kernel averaging uses the median 40th-neighbor distance as its bandwidth, and the surface is masked beyond 2.2 bandwidths from the nearest executed candidate. Smoothing with the median 100th-neighbor distance is also used to examine the sensitivity of low-error regions to removing accepted points (Supplementary Section S3). Atlas trajectories join selected candidates in execution order: round starts, best-error improvements, and endpoints.

The five-domain atlas uses separate PCA coordinates for each task and the same display limits. For each executed program, the height represents the logarithm of its largest relative error over evaluated cases. The surface combines the local kernel average with a plane plus Gaussian radial basis functions fitted by nonlinear least squares. The Bayesian information criterion selects up to five Gaussian terms, allowing at most one per 40 programs. The two surfaces are clipped to the display range before averaging. Fivefold cross-validation over distinct programs selects the weight on the fitted surface from 0 to 1 in steps of 0.05. The displayed weight uses the full sample. Held-out $R^2$ uses an outer fivefold split with weight selection repeated within each training fold. Copies of the same program remain together.

The pressure-continuation repair study uses a round's \emph{medoid}, the executed candidate closest to its mean embedding direction, to summarize movement between proposals. Distances to accepted programs from other runs test the shared solution-island hypothesis, with the trajectory's own endpoint excluded. Shuffled round membership tests whether repairs change the sampled code structures. A separate retrospective execution filter retains eight initial candidates per round and skips a later candidate only when its nearest previously retained candidate raised and their cosine similarity meets or exceeds a threshold. Skipped outcomes are excluded from the retained history. Supplementary Section S3 specifies the threshold sweep and shuffled-embedding control, separately from the run-excluded feasibility-classification analysis.

\subsection{Interventions on implementation information}\label{sec:interventions}
The documentation experiments compare the supplied Cantera documentation with its removal and with \emph{substituted-name documentation}, in which API names are replaced while the installed library remains unchanged. The three tasks shared by these configurations are used to assess dependence on supplied documentation and responses to inconsistent interface names.

The scaffolding experiment progressively adds implementation information to a prompt containing the task and real documentation: an unfilled sketch, its resolved arguments, a typed intermediate description, executable mappings for half the operations, and all mappings. These descriptions are extracted from accepted programs. At each information level, two requests are made for each of three tasks and each model, at temperature zero and a 65,536-token ceiling. Each model--level summary therefore contains six requests across three tasks. Acceptance counts use all six requests; reasoning-token medians use uncensored responses. These are descriptive summaries of repeated requests, without treating the six observations as independent task samples.

The argument-resolution experiment holds one accepted counterflow-premixed sketch fixed and varies how many of its 22 argument positions are supplied. Positions are restored in a fixed order at six levels: 0, 5, 10, 15, 20, and 22. Each level has five requests per model at temperature 0.7. Qwen uses a 65,536-token ceiling; the main DeepSeek experiment uses 131,072, with a separate 65,536-token experiment retained for budget sensitivity. Medians are calculated across all five requests at each level, with censoring counts reported separately. A median is an uncensored observation when fewer than three replies reach the ceiling; otherwise it is reported as a lower bound at that ceiling.

\subsection{Statistical summaries and resource accounting}\label{sec:resource-accounting}
Acceptance fractions use exact 95\% Clopper--Pearson intervals, and principal acceptance comparisons use two-sided Fisher exact tests. The experimental units are repeated runs of seven fixed tasks; the analyses summarize performance on this task set. Other tests are exploratory and unadjusted for multiple comparisons. Completion-token expenditure includes successful and unsuccessful requests and all logged model-call stages. Run-level distributions and total usage per accepted run are reported. Some no-answer requests have missing or zero usage fields, making the corresponding totals lower bounds; nonpositive entries are excluded from logarithmic distributions. Reasoning and answer tokens are reported separately in the controlled generation studies, together with censoring at the request ceiling.

Acceptance is also summarized by recorded completion-token expenditure. Let $y_i=1$ when run $i$ is accepted and $c_i$ denote its total recorded completion-token usage. At threshold $B$, the attained acceptance fraction is
\begin{equation}
A(B)=\frac{1}{n}\sum_{i=1}^{n}\mathbf{1}\!\left[y_i=1\ \land\ c_i\leq B\right],
\label{eq:budget-acceptance}
\end{equation}
with $n=70$ for each principal configuration. Unsuccessful runs remain in the denominator at every threshold. All accepted runs in these configurations have positive recorded usage. This retrospective statistic describes the accepted endpoints attained within $B$; it does not estimate the outcomes of new runs executed with a changed request budget. The separately executed three-round GLM baseline is retained as its own configuration.

\section{Results}\label{sec:results}

\subsection{Neuro-symbolic program synthesis across scientific domains}\label{sec:domains}

Across the five tasks, neuro-symbolic synthesis produced an accepted program in 34 of 50 runs (68\%), compared with 11 of 50 (22\%) for direct generation (Table~\ref{tab:domains}). The difference varied from one run for metabolic modeling to seven for battery modeling. These counts summarize repeated attempts at five specified tasks.

\begin{table}[!htbp]
\centering
\caption{Accepted runs out of ten with GLM5.3-Flash and a common ceiling of 655,360 completion tokens. NS denotes neuro-symbolic synthesis and N denotes direct neural generation. The Cantera row reports the pressure-continuation rerun.}
\label{tab:domains}
\rmfamily\fontsize{8.8}{11.7}\selectfont
\renewcommand{\arraystretch}{1.34}
\begin{tabularx}{\linewidth}{@{}l>{\raggedright\arraybackslash}Xrr@{}}
\toprule
\textbf{Library} & \textbf{Required calculation} & \textbf{NS} & \textbf{N} \\
\midrule
Cantera~\citep{canteraToolkit} & Peak temperature of a hydrogen--oxygen diffusion flame after pressure continuation from rescaled solutions & 6 & 0 \\
PyBaMM~\citep{sulzer2021pybamm} & Capacity in the final reference test after successive aging cycles with solid electrolyte interphase growth & 8 & 1 \\
ASE~\citep{larsen2017ase} & Adsorption energy on an fcc(111) slab after fitting the lattice constant and relaxing the adsorbate & 9 & 3 \\
PySCF~\citep{sun2018pyscf} & Final energy in a CASSCF(6,6) bond scan of hydrogen fluoride with active orbitals tracked across geometries & 3 & 0 \\
COBRApy~\citep{ebrahim2013cobra} & Maximum growth rate of a \emph{Salmonella} model after restoring a minimal subset of deleted reactions to meet a growth threshold & 8 & 7 \\
\midrule
& Total accepted out of 50 & 34 & 11 \\
\bottomrule
\end{tabularx}
\end{table}

For pressure continuation, all six neuro-symbolic runs that reached candidate execution passed the reference tests in two or three rounds. The remaining four failed during design generation. In the neural baseline, 99 of 100 rounds reached the output limit before returning a complete program. The sole complete program attempted to assign a read-only grid property and raised an exception on the first case. Thus, most baseline attempts ended before the numerical behavior of the continuation procedure could be assessed.

\begin{figure}[!htbp]
\centering
\includegraphics[width=\linewidth]{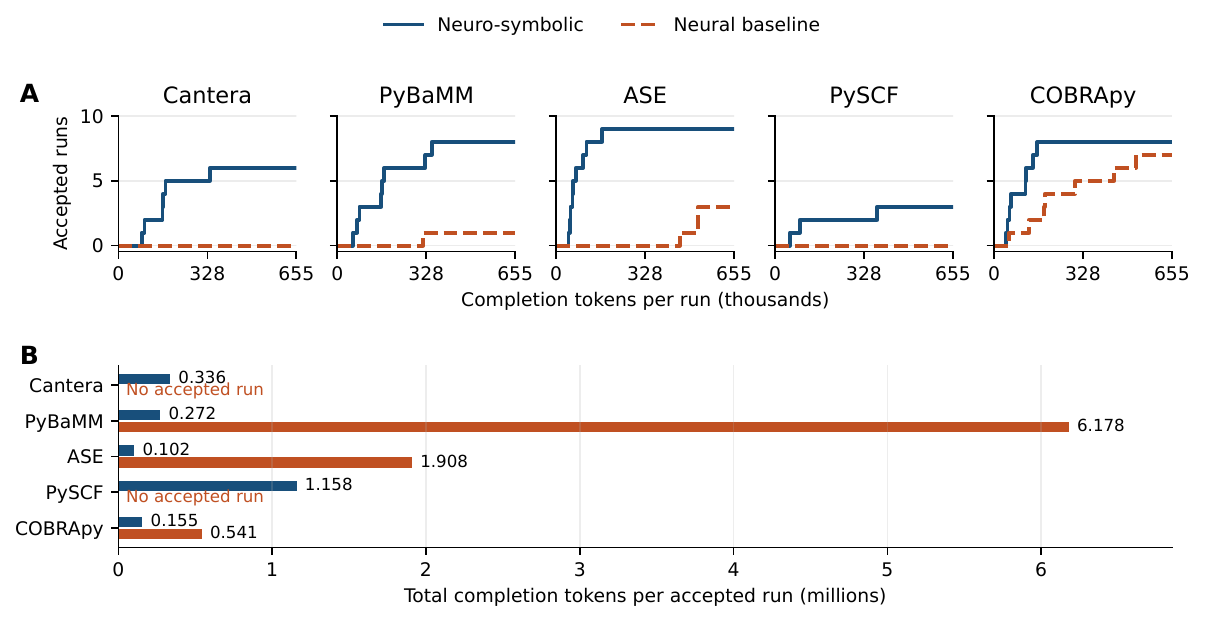}
\caption{Completion-token expenditure for the five-domain comparison. (A) Each step counts runs accepted by the indicated cumulative expenditure per run, out of ten attempts. (B) Total expenditure on all ten attempts divided by the number accepted. This ratio is undefined when no run is accepted.}
\label{fig:domaincost}
\end{figure}

Five of the six accepted Cantera runs used fewer than 196,608 completion tokens, the nominal neuro-symbolic allocation in the original combustion experiment (Fig.~\ref{fig:domaincost}A). The rerun also changed the request schedule and time limits, so its higher acceptance cannot be attributed to the token ceiling alone. Across all five tasks, dividing total expenditure, including unsuccessful attempts, by total acceptances gives approximately 289,000 completion tokens per accepted run for neuro-symbolic synthesis and 2.57 million for direct generation. On COBRApy, where acceptance differed by only one run, the corresponding expenditures were approximately 155,000 and 541,000 tokens (Fig.~\ref{fig:domaincost}B).

\begin{figure}[!htbp]
\centering
\includegraphics[width=\linewidth]{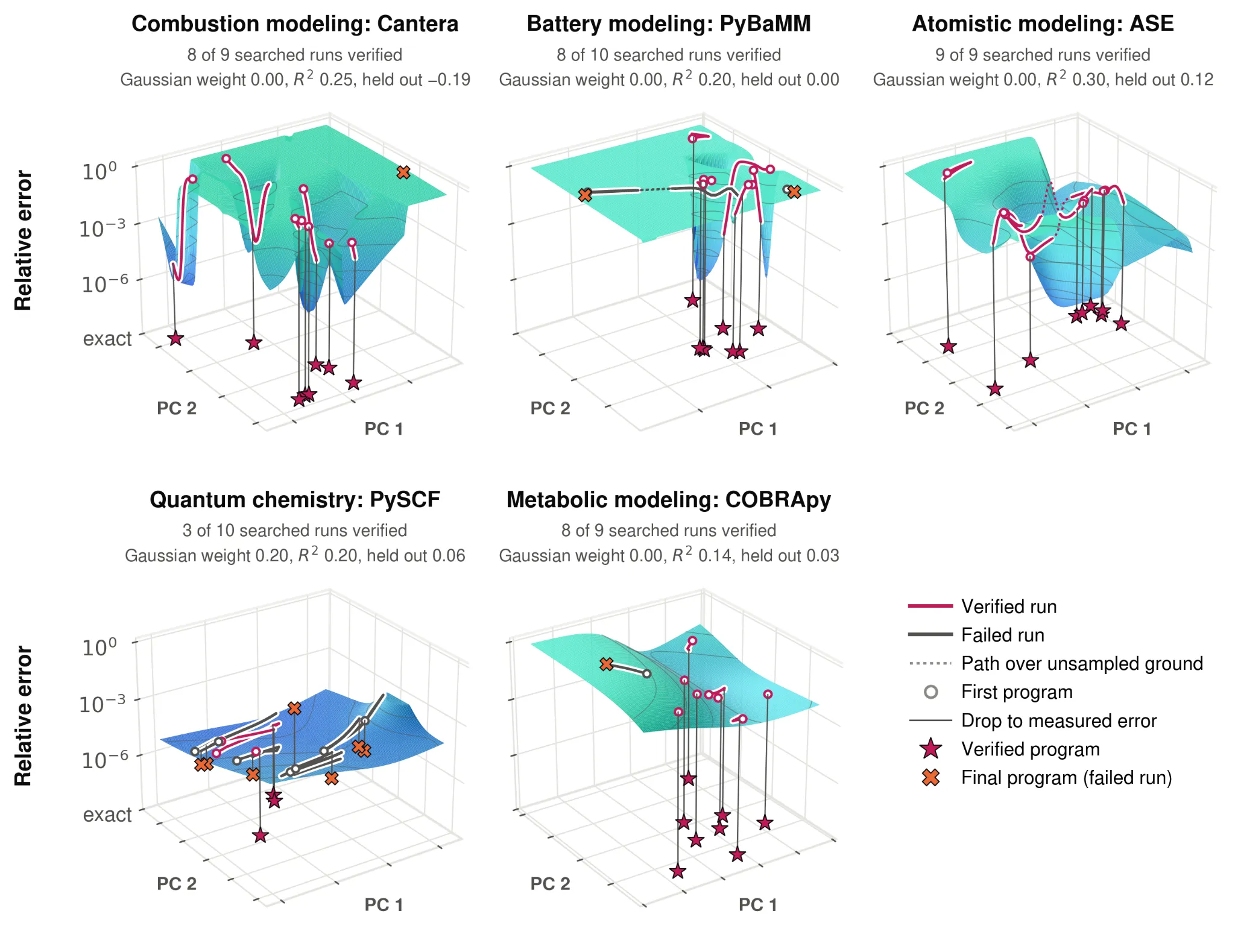}
\caption{Numerical errors and search trajectories for GLM5.3-Flash. The Cantera panel shows shock-tube species prediction (OOD1) from the combustion study. Table~\ref{tab:domains} uses pressure continuation (OOD2). Panel counts exclude runs that ended before search. Each path follows round starts, improvements and the final candidate on the fitted surface. Vertical lines connect endpoints to measured errors. Exceptions occupy the upper cap and the label \emph{exact} denotes the $10^{-9}$ display floor. Gaussian weight gives the contribution of the fitted plane and Gaussian terms. The two $R^2$ values describe the fit to observed and held-out programs, respectively.}
\label{fig:domainatlas}
\end{figure}

The availability of numerical feedback varied substantially across libraries (Fig.~\ref{fig:domainatlas}). Only 15\% of the 1,073 PyBaMM candidates returned a value, yet eight runs were accepted. In PySCF, 96\% of 142 candidates returned a value, but only three runs were accepted. All seven unsuccessful PySCF searches approached a relative error of approximately $2.14\times10^{-6}$. A small discrepancy in the final energy therefore persisted even when most candidate programs completed the orbital scan. Across the five panels, held-out $R^2$ ranged from $-0.19$ to $0.12$. The surfaces summarize sampled programs and provide little predictive information about the errors of unseen implementations.

\begin{figure}[!htbp]
\centering
\includegraphics[width=0.89\linewidth]{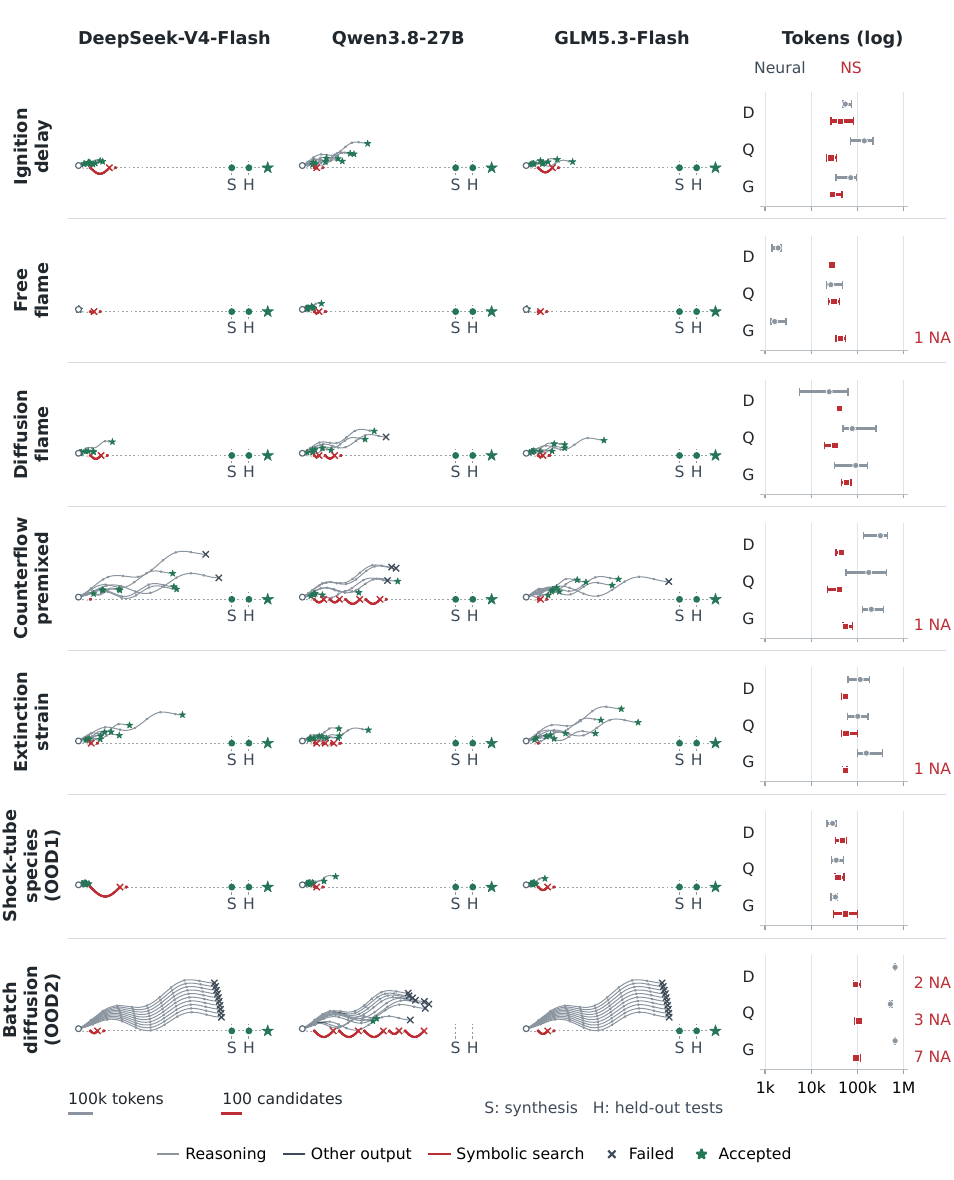}
\caption{Search trajectories and completion-token usage across seven tasks and three models. Grey paths show ten neural-baseline runs per model--task pair; red segments show one representative neuro-symbolic run. Grey arc lengths scale with completion tokens and red arc lengths with candidate visits, including cached and repeated entries. Stars denote acceptance and crosses failure. The representative symbolic path is the earliest accepted multi-round run, otherwise the earliest accepted run, or the earliest run if all failed. Right-hand panels show median tokens and interquartile ranges on a shared logarithmic scale. OOD1 and OOD2 identify shock-tube species prediction and pressure continuation, respectively, as defined in Section~\ref{sec:design}.}
\label{fig:all_chains}
\end{figure}

The contrast between Cantera, PyBaMM and PySCF raises two questions about unsuccessful searches. Did the generated design admit alternatives that remained untested? When candidates returned numerical values, did their errors help distinguish those alternatives? The remaining analyses examine these questions across seven Cantera calculations and three models. Figure~\ref{fig:all_chains} summarizes the trajectories and expenditure in this separate combustion study.

\subsection{Candidate-space coverage and model-guided discovery}\label{sec:coverage}
\subsubsection{Reconstruction and coverage of proposed programs}
The reconstruction of 345 proposals from 190 neuro-symbolic runs yielded 186,385 candidate entries (Table~\ref{tab:reconstruction}). Every enumeration order and the source text of all 12,199 executed entries were reproduced. These executions represent 6.5\% of the generated entries and 9,972 distinct Python programs. The median proposal contains 32 candidates and the largest 76,832. Thus, the number of executions before termination does not measure the size of the space induced by a proposal.

\begin{table}[htbp]
\centering
\caption{Candidate-space reconstruction for the three principal neuro-symbolic configurations. Each variant-and-argument combination is counted as an entry within its design.}
\label{tab:reconstruction}
\rmfamily\fontsize{8.8}{11.7}\selectfont
\renewcommand{\arraystretch}{1.34}
\begin{tabular}{@{}lrrrr@{}}
\toprule
\textbf{Configuration} & \textbf{Runs reaching search} & \textbf{Proposals} & \textbf{Entries} & \textbf{Executed} \\
\midrule
DeepSeek-V4-Flash & 64 & 106 & 75,418 & 4,195 \\
Qwen3.8-27B & 67 & 158 & 11,979 & 5,822 \\
GLM5.3-Flash & 59 & 81 & 98,988 & 2,182 \\
\midrule
Total & 190 & 345 & 186,385 & 12,199 \\
\bottomrule
\end{tabular}
\end{table}

Of the 173 accepted runs, 57 accept the first candidate of the initial design, 52 accept a later candidate of that design, 28 accept the first candidate of a repaired design, and 36 accept a later candidate of a repaired design. Thus, 88 runs find their accepted program after evaluating another completion of the successful proposal, and 64 find it after design repair. Both within-design enumeration and changes between designs occur in the trajectories of accepted runs.

\begin{figure}[!htbp]
\centering
\includegraphics[width=0.79\linewidth,height=0.76\textheight,keepaspectratio]{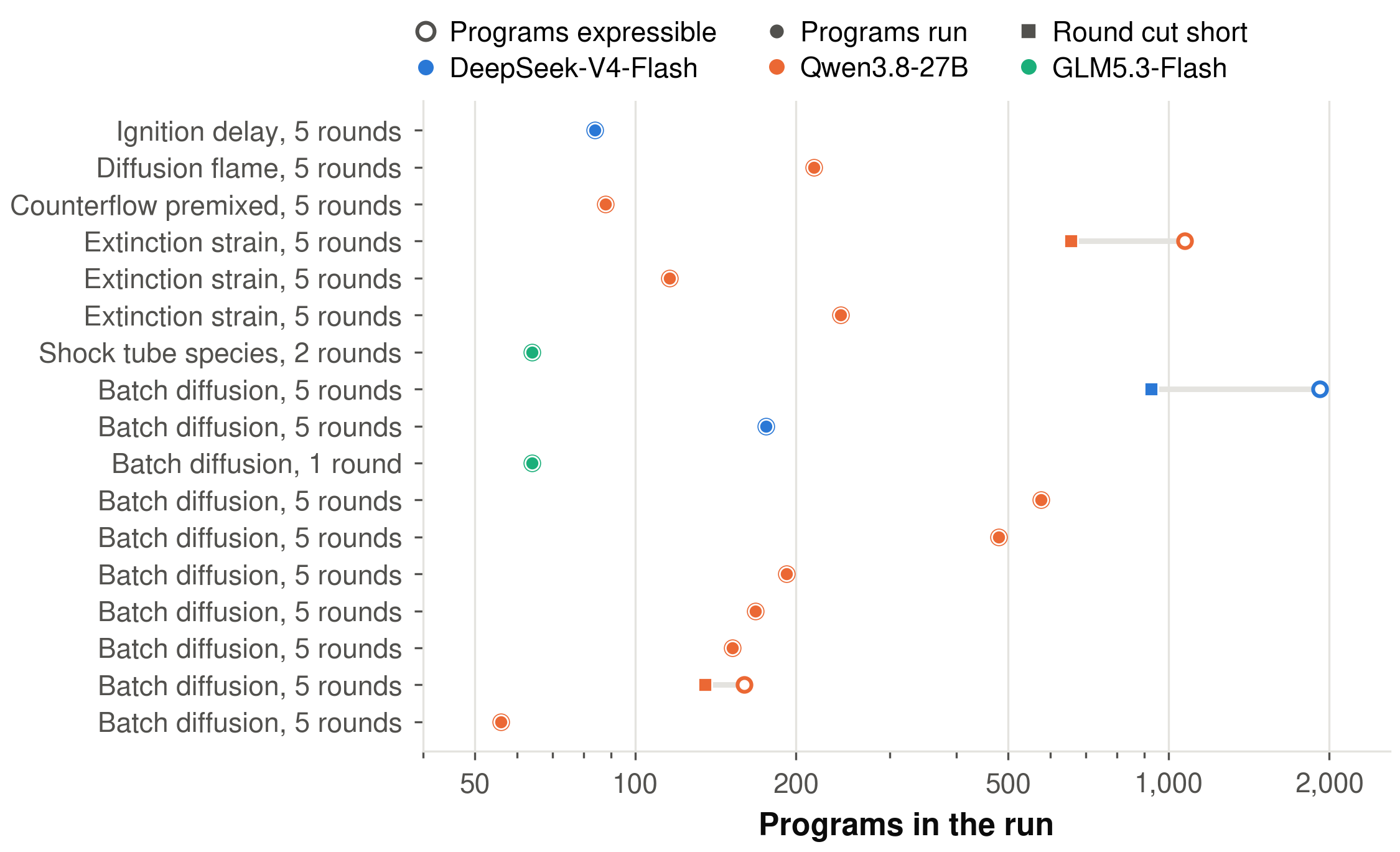}
\caption{Generated and executed candidate counts for the 17 unsuccessful runs that reached search. Circles show generated entries, solid markers executed entries, and squares runs with at least one truncated round. Fourteen runs exhaust every design, including eight pressure-continuation runs. Ten of the 17 runs concern pressure continuation (batch diffusion in the labels).}
\label{fig:failures}
\end{figure}

Fourteen of the 17 unsuccessful runs that reached search exhausted every generated design (Fig.~\ref{fig:failures}). Eight of these exhausted runs concern pressure continuation and six concern other tasks. Pressure continuation accounts for ten of the 17 unsuccessful searched runs overall, including seven Qwen runs. The remaining three unsuccessful runs leave at least one design truncated by the candidate or time limit. An exhausted design requires a change to its structure, implementation variants, or argument domains to admit further possibilities; reordering its executed candidates leaves the outcome unchanged. A further 20 runs failed before candidate search began, distinguishing failures during design generation or validation from failures during search.

\subsubsection{Information in model-derived ordering}\label{sec:ranking}
\begin{figure}[!htbp]
\centering
\textbf{(a) Position of the accepted program}\par\smallskip
\includegraphics[width=.88\linewidth,height=.34\textheight,keepaspectratio]{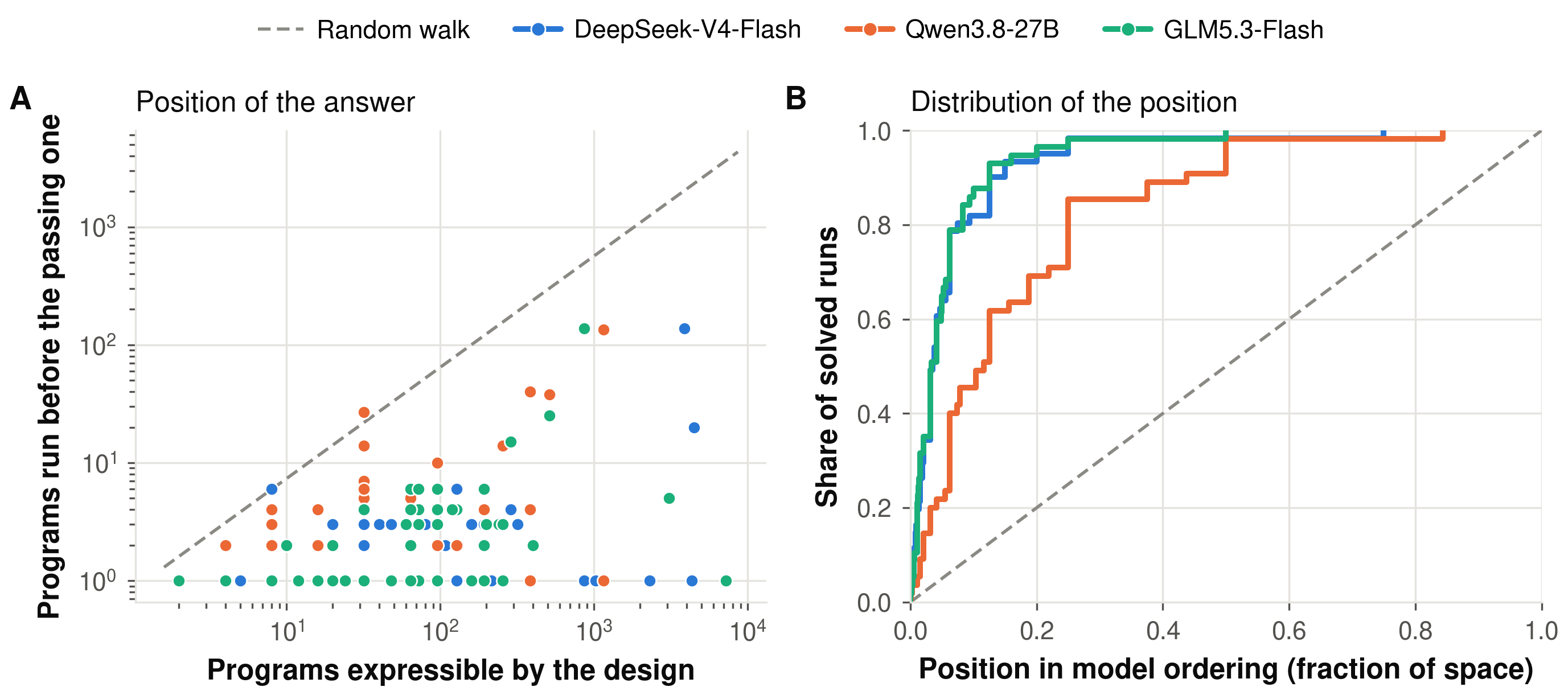}\par\medskip
\textbf{(b) Comparison of orderings}\par\smallskip
\includegraphics[width=.85\linewidth,height=.30\textheight,keepaspectratio]{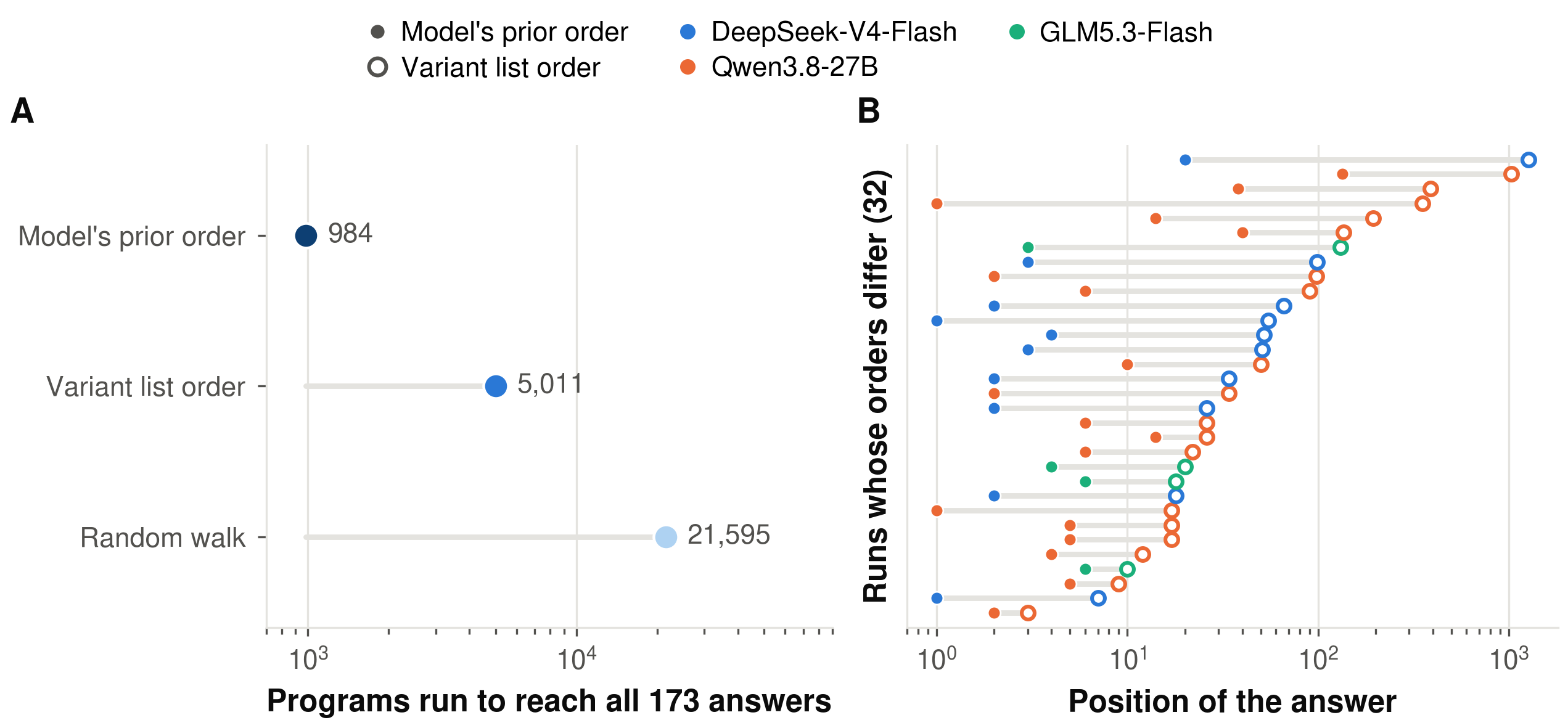}
\caption{Positions of the identified accepted programs in 173 accepted runs. (a) Absolute position versus design size and cumulative normalized positions, with uniform-order expectations. (b) Summed positions under model-score, variant-list, and uniform random orderings, and individual changes in the 32 runs affected by the scores. Each comparison follows the same accepted program within its successful proposal.}
\label{fig:ranks}
\end{figure}

Figure~\ref{fig:ranks} compares the positions of the 173 accepted endpoints with their proposal sizes and with reference orderings of the same candidates. The mean normalized position is 0.0946, compared with 0.5227 for uniformly relocating those same endpoints; the median absolute position is two and the median successful-proposal size is 40. The accepted endpoint is the first candidate in 85/173 successful proposals (49.1\%), compared with an expectation of 7.86 under the uniform reference. The one-sided Monte Carlo tail probability is below $5\times10^{-6}$. These measurements describe the endpoints selected by the original first-acceptance search, with the conditioning specified in Section~\ref{sec:reconstruction}.

Retaining the original variant-list order while setting all scores equal provides a second placement comparison. The model scores move the observed accepted endpoint earlier in 32 runs, later in none, and leave its position unchanged in 141 (one-sided sign comparison, $p=2.33\times10^{-10}$). The summed endpoint positions are 984 under score ordering, 5,011 under list ordering, and an expected 21,595 under uniform ordering. The last comparison gives a factor of 21.9 for reaching these same programs. Because other unexecuted programs may also pass, this factor is an upper bound on the corresponding first-acceptance comparison within the successful proposals.

In 50 exhausted rounds containing both numerical returns and exceptions (2,924 entries), the probability that a returning candidate receives a higher model score than a raising candidate, with half credit for ties, is 0.583 (within-round permutation $p=0.0005$). This measures score discrimination for execution feasibility. In 46 exhausted rounds varying both variant choice and argument filling, the mean shares of feasibility variation attributed to these choices are 0.336 and 0.501, respectively, with filling larger in 24 rounds. However, all argument fillings within a variant combination receive the same score. The model preferences therefore leave some choices that affect execution tied.

\subsection{Numerical landscapes and solution-region structure}\label{sec:landscapes}
\subsubsection{Relation between model ordering and numerical error}
\begin{figure}[!htbp]
\centering
\includegraphics[width=0.99\linewidth,height=0.76\textheight,keepaspectratio]{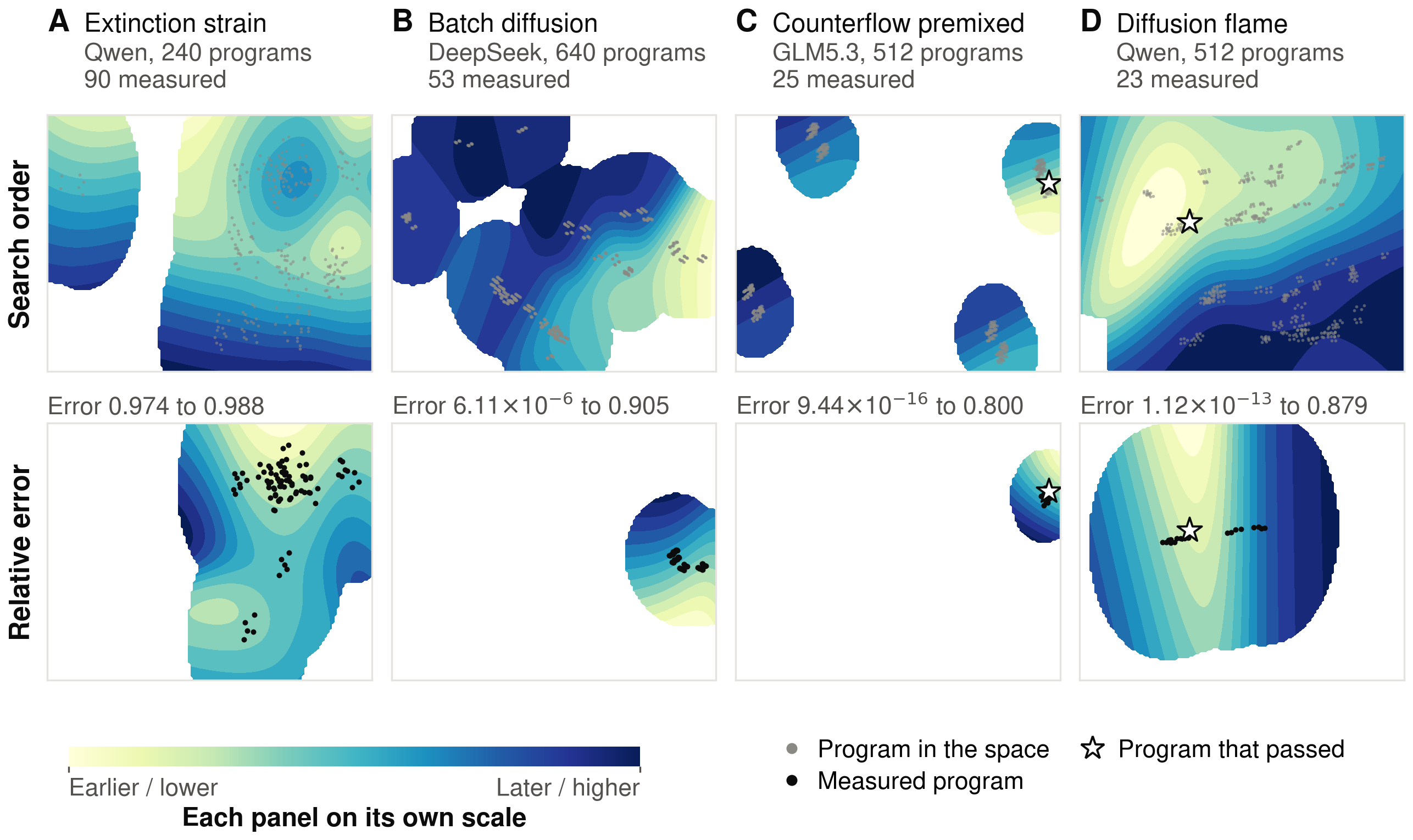}
\caption{Enumeration order (upper panels) and numerical error (lower panels) for four designs, using common coordinates within each design. Grey points are generated candidates, black points measured numerical outcomes, and stars accepted programs. The lower panels contain 90, 53, 25, and 23 measured entries. Color scales are specific to each panel.}
\label{fig:ordererror}
\end{figure}

Figure~\ref{fig:ordererror} places enumeration order and numerical error in the same projected coordinates for four designs. Enumeration order is available for every generated candidate, whereas error is available only for executed programs that return numbers. For example, the illustrated DeepSeek pressure-continuation design has numerical errors for 53 of 640 entries, and the GLM counterflow-premixed design for 25 of 512. Across all reconstructed designs, only 1,566 entries, or 0.84\% of the generated space, have numerical outcomes.

In eight large successful proposals selected for the order-field analysis, enumeration order has positive spatial autocorrelation relative to permuted assignments ($p=0.001$ in each). Nearby source representations often share implementation variants and similar enumeration positions. The separate error-field analysis contains 20 rounds meeting the numerical-return criterion; five have significant error autocorrelation at the nominal 0.05 level. Numerical-error structure is therefore inconsistent across those rounds. Across the 61 rounds with at least four finite errors and more than one error value, the pooled within-round rank correlation between order and numerical error is 0.069 (1,229 numerical returns; permutation $p=0.013$). The ordering and scalar discrepancies thus provide different information about the executed candidates.

\subsubsection{Numerical-error atlas and discontinuous acceptance}
\begin{figure}[!htbp]
\centering
\includegraphics[width=0.99\linewidth,height=0.76\textheight,keepaspectratio]{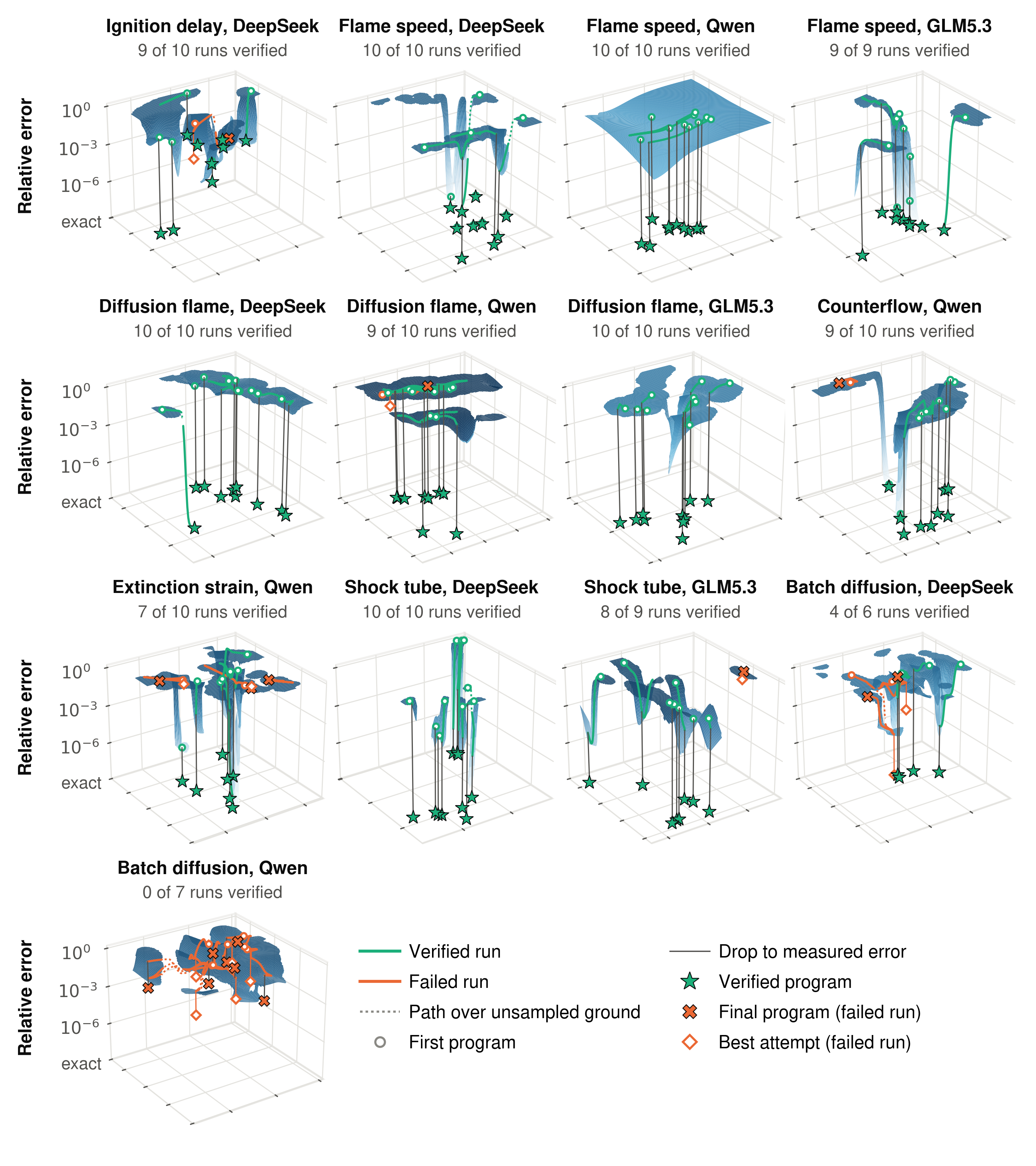}
\caption{Numerical-error atlas for 13 task--model groups in neuro-symbolic runs with at least 200 executed entries. Each panel uses its own two principal components. The surface averages displayed log relative errors with the 40th-neighbor bandwidth and is masked beyond executed-candidate support. Exceptions and errors above unity occupy the upper cap; the lower floor, labeled exact, is $10^{-9}$. Paths join actual selected candidates in execution order and are projected onto the surface. Green paths end in acceptance (stars), orange paths in failure (crosses); diamonds mark closest measured approaches and open circles starts.}
\label{fig:surface}
\end{figure}

The numerical-error atlas extends this comparison to all 13 task--model groups with at least 200 executed entries (Fig.~\ref{fig:surface}). Each panel combines the error observations with selected candidate trajectories in its own PCA coordinates. Green paths end at accepted programs and orange paths end without acceptance. The high display region combines exceptions with relative errors at or above unity; low regions reflect measured errors near accepted programs. Direct execution traces provide the numerical counterpart to this geometric view.

Of the 12,199 executed entries, 10,633 (87.2\%) raise exceptions, 1,393 (11.4\%) return incorrect numerical values, and 173 (1.4\%) are accepted. In nine atlas panels, fewer than one in eight executed candidates returns a number. Much of the high surface therefore represents execution failure. The low regions depend strongly on the accepted observations: with the broader 100th-neighbor smoothing, removing accepted points changes the minimum smoothed error for DeepSeek diffusion flame from approximately $10^{-8.93}$ to $10^{-0.04}$. Supplementary Section S3 shows this sensitivity explicitly. The atlas identifies where measured low-error outcomes occur; its interpolated shape depends on their sampling and the smoothing bandwidth.

\begin{figure}[!htbp]
\centering
\includegraphics[width=0.99\linewidth,height=0.76\textheight,keepaspectratio]{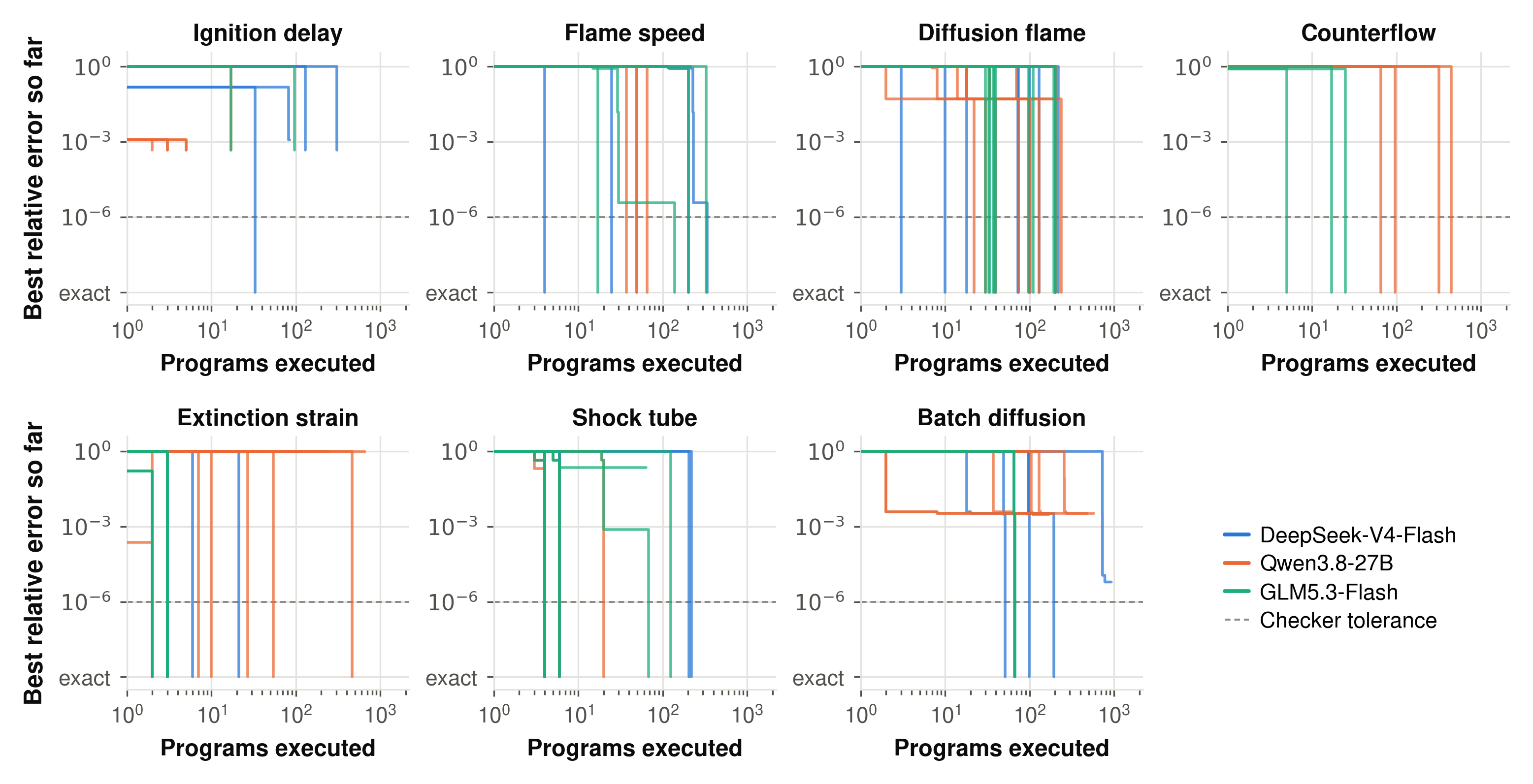}
\caption{Running minimum of displayed relative error versus cumulative executed candidates, by task and model. Raised executions and finite errors at or above unity occupy the upper cap. Measured errors below $10^{-9}$ are clipped to the lower floor; acceptance is indicated separately. The dashed line denotes the relative-error branch of the checker.}
\label{fig:convergence}
\end{figure}

The direct traces in Fig.~\ref{fig:convergence} show how often acceptance is reached without prior numerical improvement. Of 173 accepted runs, 57 accept the first candidate. Among the remaining 116, 66 (56.9\%) produce no numerical result before acceptance. Only four accepted runs reach a relative error below $10^{-3}$ before acceptance. Hence, many searches move directly from execution failure to an acceptable numerical result. Exception diagnostics remain available during these searches, even when a numerical discrepancy is absent; Section~\ref{sec:repair} examines how those diagnostics change during repair.

\subsubsection{Repeated numerical outcomes within a typed design}
\begin{figure}[!htbp]
\centering
\includegraphics[width=0.99\linewidth,height=0.76\textheight,keepaspectratio]{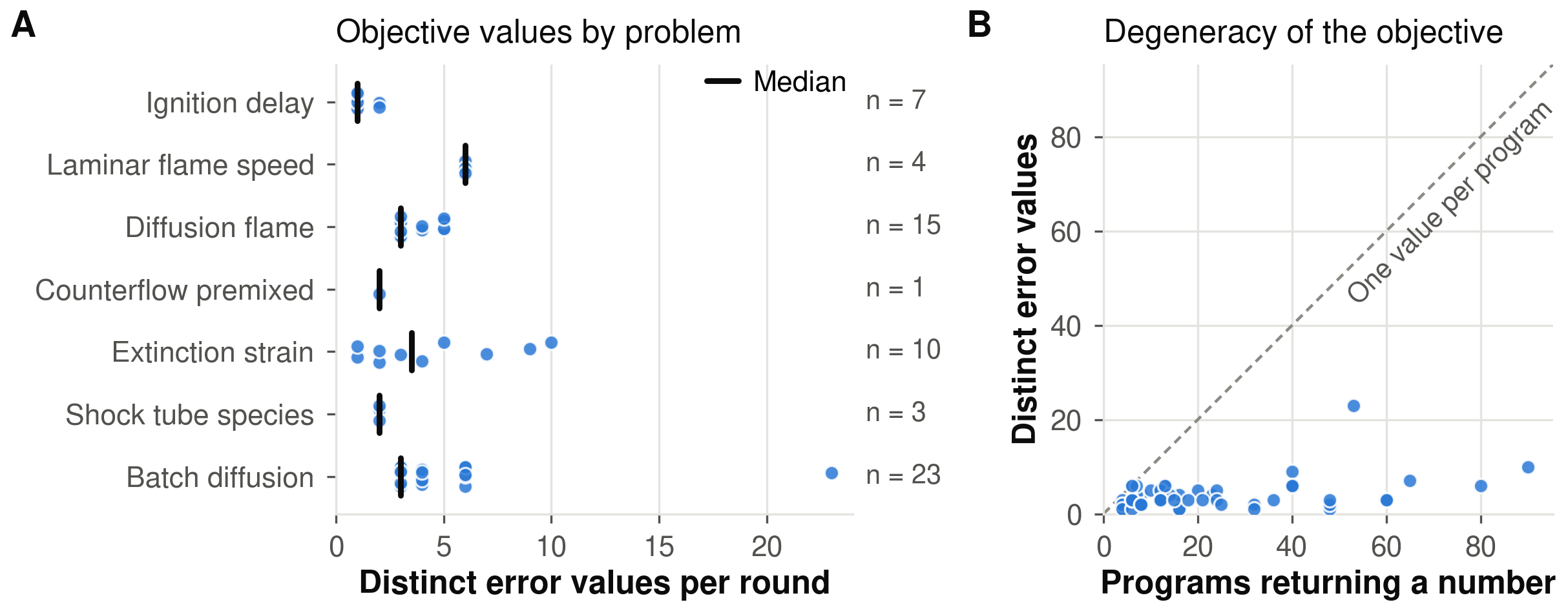}
\caption{Distinct numerical-error values in 63 rounds with at least eight executed candidates and four numerical returns. (A) Distribution by task; (B) error levels versus numerical returns. The diagonal represents a distinct scalar error for every returning candidate.}
\label{fig:levels}
\end{figure}

Numerical returns often repeat the same scalar error across distinct implementations. In the 63 rounds with at least eight executed candidates and four numerical returns, the median round contains 12 returning candidates but only three distinct error levels (Fig.~\ref{fig:levels}). Thirty-eight rounds (60.3\%) have at most three levels and 15 have at most two. These repeated values reduce the information available for ranking the remaining argument and implementation choices by numerical discrepancy.

\begin{figure}[!htbp]
\centering
\includegraphics[width=0.84\linewidth,height=0.76\textheight,keepaspectratio]{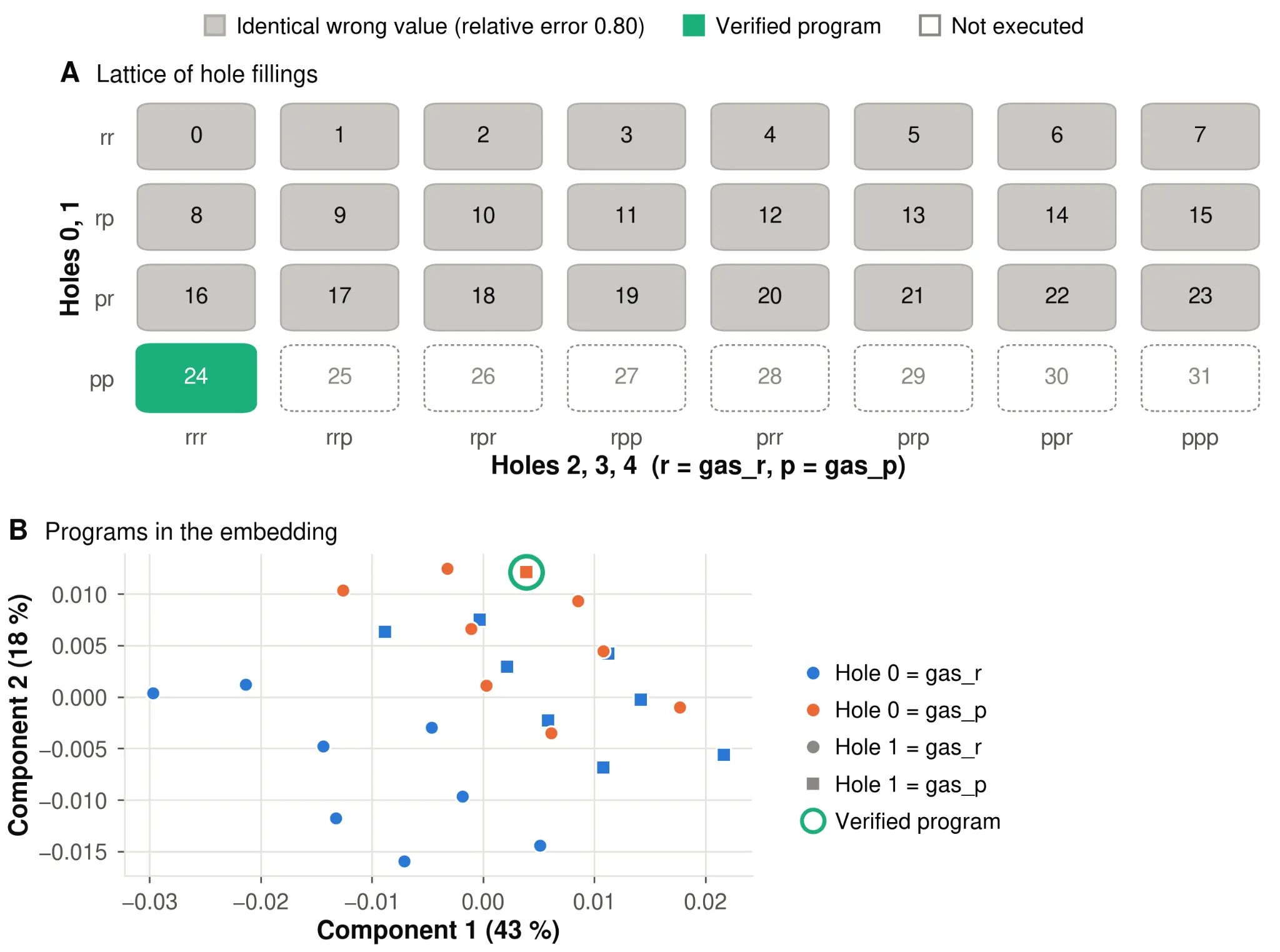}
\caption{Argument-choice lattice for a GLM counterflow-premixed design with a fixed implementation variant. (A) Five binary gas-object choices give 32 assignments. The first 24 executed assignments return the same incorrect value, the 25th is accepted, and seven remain unvisited. All assignments share the model score of 0.273. (B) PCA of the 25 executed programs, with color and marker shape indicating the gas-object assignments at holes 0 and 1, respectively.}
\label{fig:lattice}
\end{figure}

A GLM counterflow-premixed design provides a discrete example (Fig.~\ref{fig:lattice}). Five argument holes each admit the reactant or product gas object, \texttt{gas\_r} or \texttt{gas\_p}, yielding 32 assignments for a fixed implementation variant. All receive the same model score of 0.273. The first 24 executed assignments return the same incorrect result, with relative error 0.7998611, and the 25th is accepted. In the accepted assignment, the first two positions both use \texttt{gas\_p}; every preceding assignment differs at one or both positions. The accepted assignment combines both choices, while preceding assignments with only one of them retain the same numerical error. Search stops with seven assignments unvisited.

In this proposal, median cosine similarity among candidate sources is 0.99970, and cosine distance correlates 0.364 with the number of different hole assignments. The embedding captures some source variation, while the repeated scalar errors do not distinguish which argument should change.

Under the retrospective execution filter defined in Section~\ref{sec:geometry}, 19.3\% of executions can be skipped with no accepted endpoint lost, or 35.9\% with one lost. These savings do not establish an advantage specific to code geometry. At the unrestricted threshold, the original embeddings skip 77.5\% of executions with six accepted endpoints lost, while shuffled embedding vectors skip 79.4\% with ten lost. Thus, comparable skipping is possible after breaking the correspondence between source and embedding, although the shuffled control was not tested at the conservative thresholds. Supplementary Section S3 gives the threshold sweep and controls. An exploratory replay of nine successful execution prefixes under alternative search policies is reported in Supplementary Section S7.

\subsection{Repair trajectories and the solution-island hypothesis}\label{sec:repair}
\subsubsection{Program-space movement and distance to accepted programs}
The next question is whether repair moves a search toward a shared region of accepted programs. Under the shared solution-island hypothesis defined in Section~\ref{sec:intro}, distances to accepted programs from other runs would decrease during repair. Each run's own accepted endpoint is excluded from this distance, and the resulting geometric description is compared with its execution failures.

\begin{figure}[!htbp]
\centering
\includegraphics[width=0.99\linewidth,height=0.76\textheight,keepaspectratio]{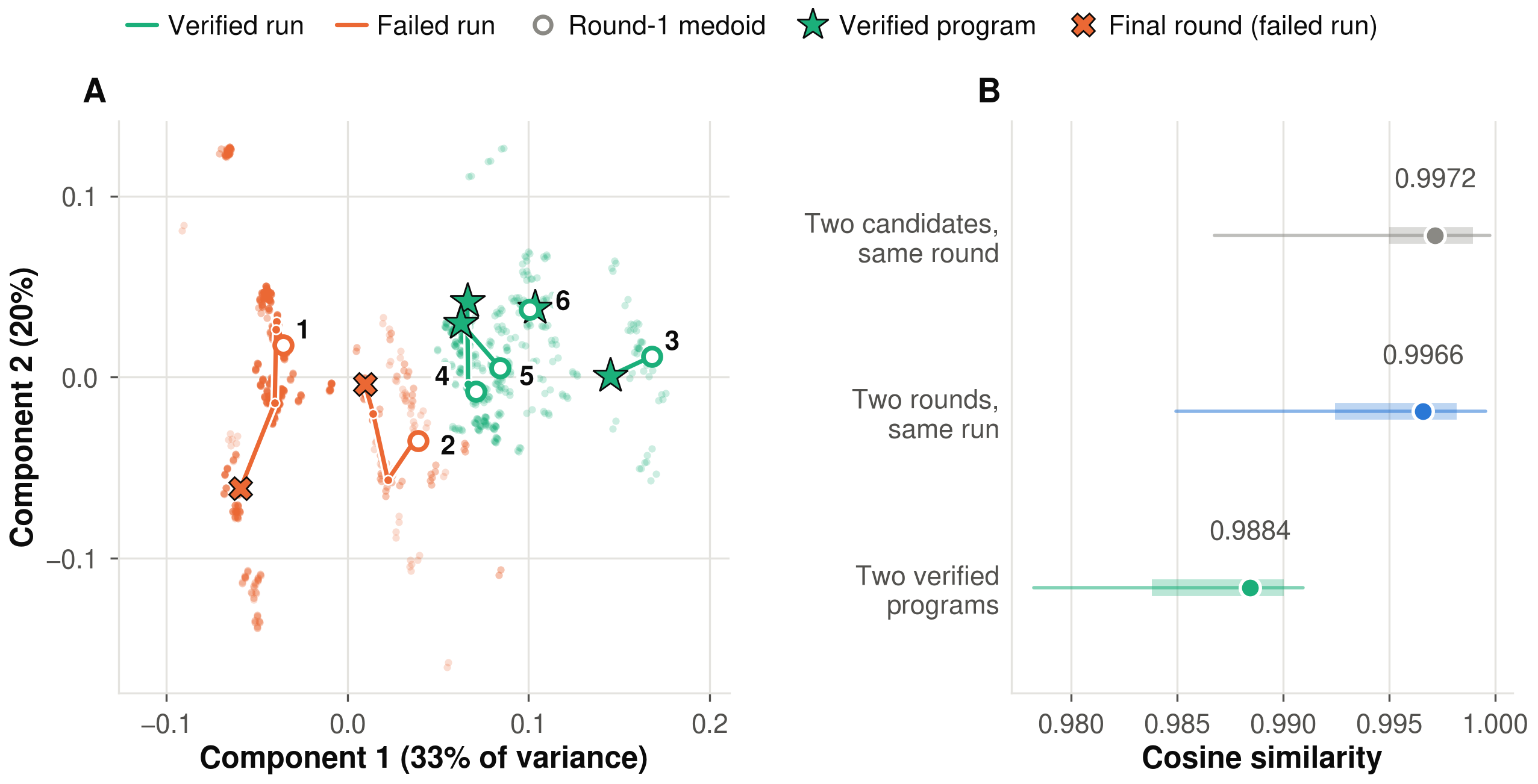}
\caption{Repair trajectories for six pressure-continuation runs generated and repaired with DeepSeek. (A) Round medoids in the first two principal components, which retain 53\% of embedding variance; paths of accepted runs end at the accepted program and failed paths at the last-round medoid. (B) Pairwise cosine-similarity distributions in the original embedding, with medians, interquartile ranges, and 5th--95th percentiles.}
\label{fig:islands}
\end{figure}

The pressure-continuation case study contains six DeepSeek runs that reach search, four accepted and two unsuccessful. The six runs span 19 rounds, 1,515 executed entries, and 987 distinct Python programs. Their trajectories in Fig.~\ref{fig:islands}A follow round medoids and end at the accepted program in accepted runs. The first two principal components retain approximately 33\% and 20\% of the embedding variance. In the full embedding space, median cosine similarity is 0.99716 within a round, 0.99658 across rounds of the same run, and 0.9884 between accepted programs (Fig.~\ref{fig:islands}B). Accepted implementations are more dispersed than the local variants in this representation. Three of the four accepted runs end farther from other runs' accepted programs than they start, and the distances clearly separate accepted and unsuccessful runs (in certain cases full-space distances differ from the 2-D projection of the runs, and hence no clear separation might be visible). Distances to other runs' accepted programs therefore do not consistently decrease during repair.

Repairs change the sampled code structures across the larger multi-round subset. In 80 runs with at least two rounds and four executed candidates, differences between rounds account for a mean 0.146 of the embedding spread (bootstrap 95\% interval 0.110--0.186), compared with 0.028 after shuffling round membership. The geometric analysis thus detects changes between designs, even though distance to other accepted programs does not track success in the pressure-continuation case.

\subsubsection{Persistence of implementation failures}
\begin{figure}[!htbp]
\centering
\includegraphics[width=0.79\linewidth,height=0.76\textheight,keepaspectratio]{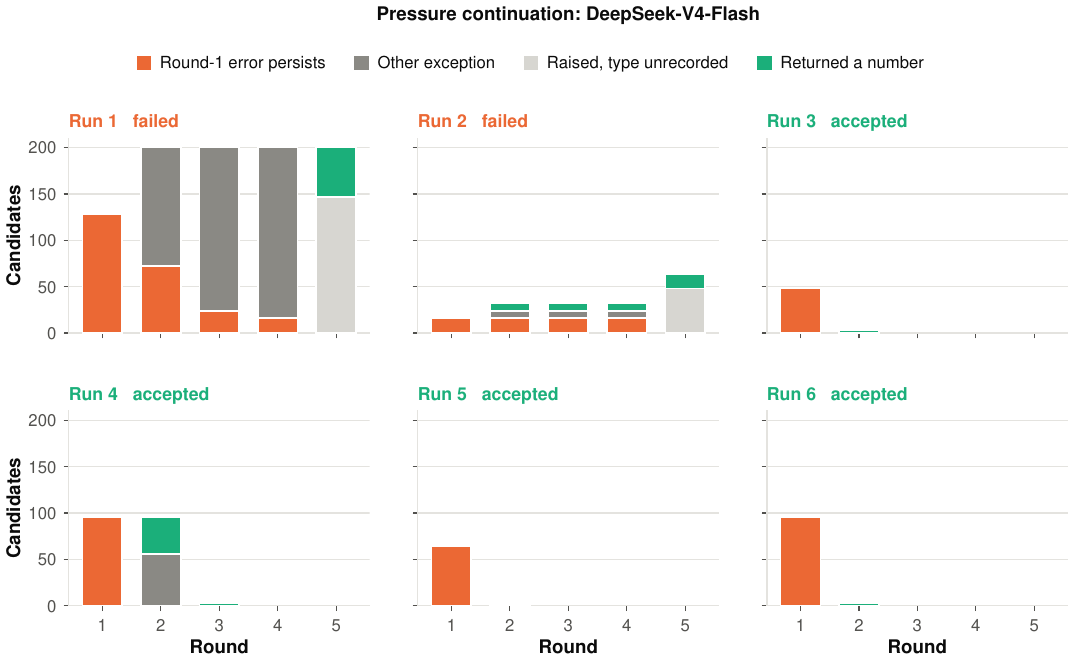}
\caption{Execution outcomes by repair round for the same six DeepSeek pressure-continuation runs. Orange denotes the initial composition-string parsing failure, grey other or unclassified exceptions, and green numerical returns. Accepted runs eliminate the initial error in their first repair; failed runs retain it through their first three repairs. Final rounds of accepted runs stop at the first accepted candidate.}
\label{fig:repairerrors}
\end{figure}

Execution failures distinguish the six pressure-continuation runs more directly (Fig.~\ref{fig:repairerrors}). Every initial design produces a composition-string parsing error. All four accepted runs remove this error in the first repair. The two unsuccessful runs retain it through the first three repairs while adding other interface-related failures. Persistence across these repairs contrasts with the immediate removal of the initial error in accepted runs.

The repair model receives selected candidate programs, casewise results, grouped exceptions, and interface information. In this case study, removal of the common parsing failure separates the successful repairs from the failed ones, whereas code distance does not. Tracking the persistence of specific failures therefore supplies a useful account of progress when most candidate executions return no numerical value.

\subsection{Effects of documentation and program representation}\label{sec:representation}
\subsubsection{Documentation dependence and response to inconsistent interfaces}
\begin{figure}[!htbp]
\centering
\includegraphics[width=0.79\linewidth,height=0.76\textheight,keepaspectratio]{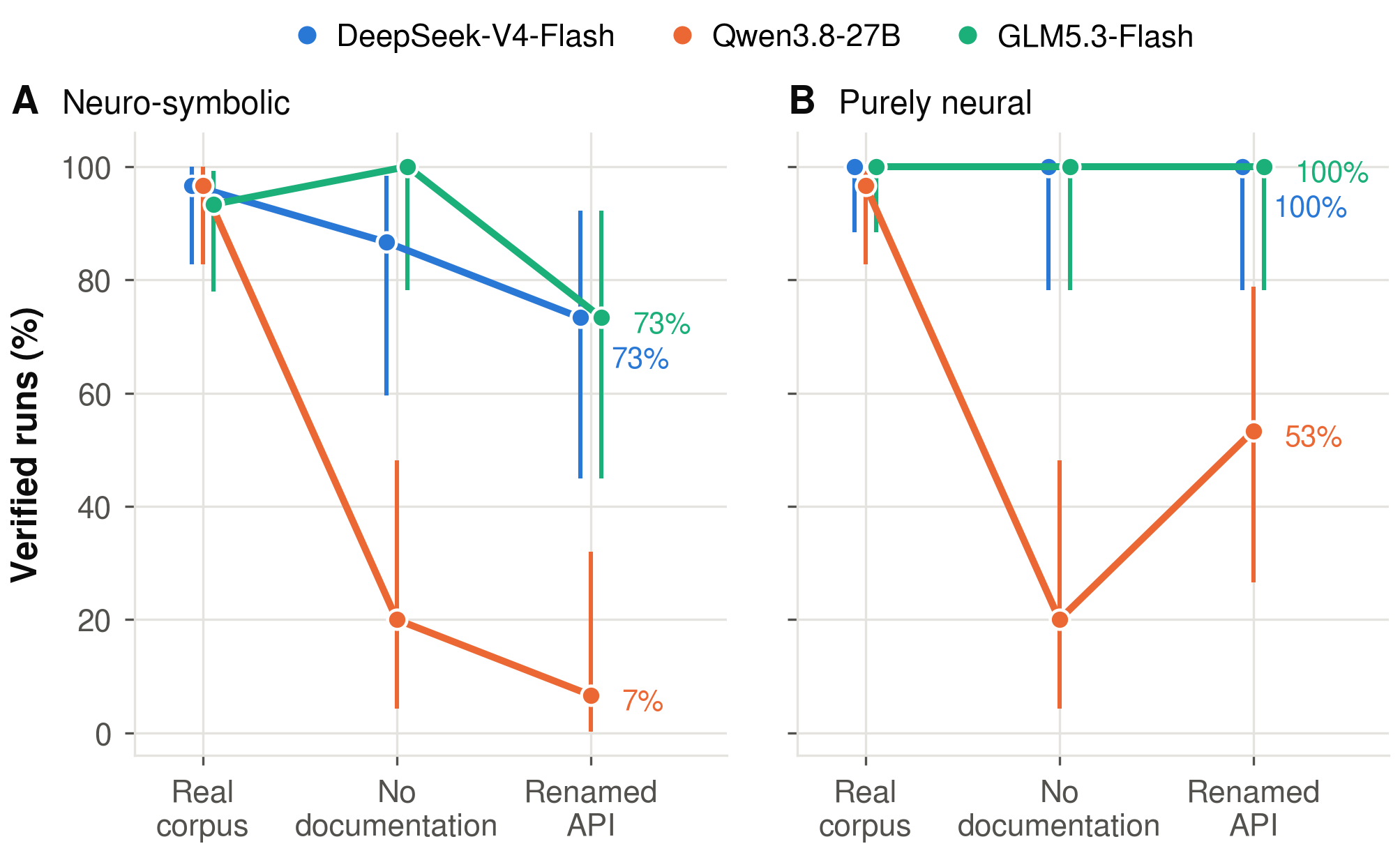}
\caption{Acceptance with real documentation, no documentation, and substituted-name documentation (renamed API in the figure). (A) Neuro-symbolic synthesis; (B) neural baseline. Each comparison uses the same three tasks, with 30 real-documentation runs and 15 runs per intervention. Error bars are exact 95\% binomial intervals. The executable Cantera API remains unchanged.}
\label{fig:docs}
\end{figure}

Documentation changes reveal model-dependent sensitivity even when real-documentation acceptance is similar (Fig.~\ref{fig:docs}). The shared three-task subset contains 30 real-documentation runs and 15 runs for each intervention and procedure. For Qwen, both procedures fall from 29/30 accepted with real documentation to 3/15 without it. With substituted-name documentation, the neuro-symbolic procedure accepts 1/15 and the neural baseline 8/15. The DeepSeek neuro-symbolic counts are 29/30, 13/15, and 11/15 for real, absent, and substituted-name documentation; GLM gives 28/30, 15/15, and 11/15. The DeepSeek and GLM neural baselines accept all 15 runs in both interventions. These differences identify dependence on the supplied interface information within the same task set.

\begin{figure}[!htbp]
\centering
\includegraphics[width=0.99\linewidth,height=0.76\textheight,keepaspectratio]{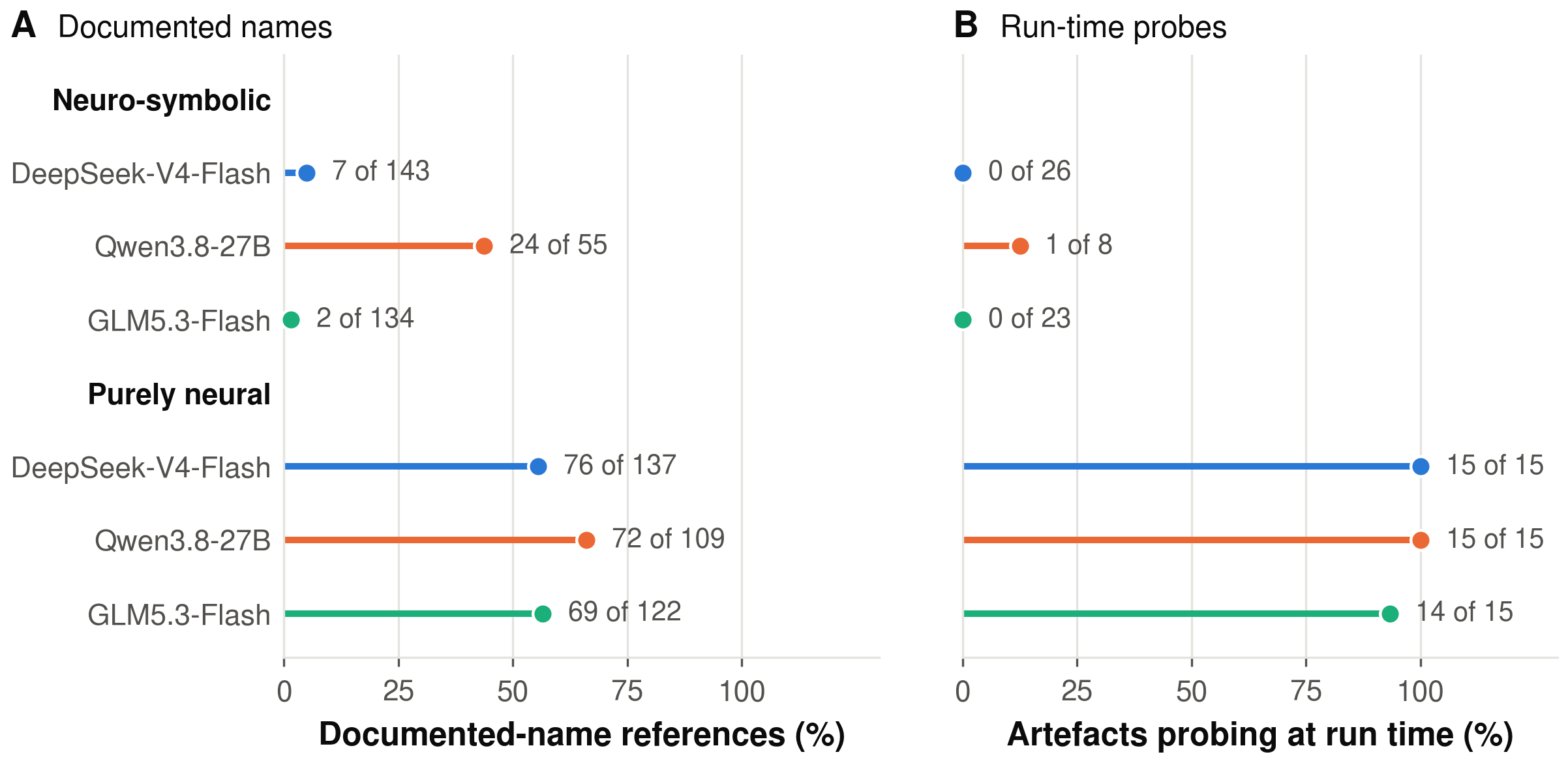}
\caption{Generated interface references under substituted-name documentation. (A) Fractions and counts of references using substituted names; (B) fractions of artifacts containing runtime attribute probes. Counts refer to the generated-artifact stage identified in each panel.}
\label{fig:provenance}
\end{figure}

The generated code shows how the two representations handle inconsistent names (Fig.~\ref{fig:provenance}). Substituted names account for 7/143, 24/55, and 2/134 interface references in the DeepSeek, Qwen, and GLM typed designs. In contrast, 44 of 45 neural-baseline programs contain runtime attribute probes, allowing them to test available names and select an alternative during execution. Typed designs seldom contain this mechanism, although the interface validator can supply real alternatives after rejecting an invalid name. The representation therefore affects both the set of generated implementations and the mechanisms available to resolve inconsistent documentation.

\subsubsection{Typed specifications and executable library mappings}
\begin{figure}[!htbp]
\centering
\includegraphics[width=0.99\linewidth,height=0.76\textheight,keepaspectratio]{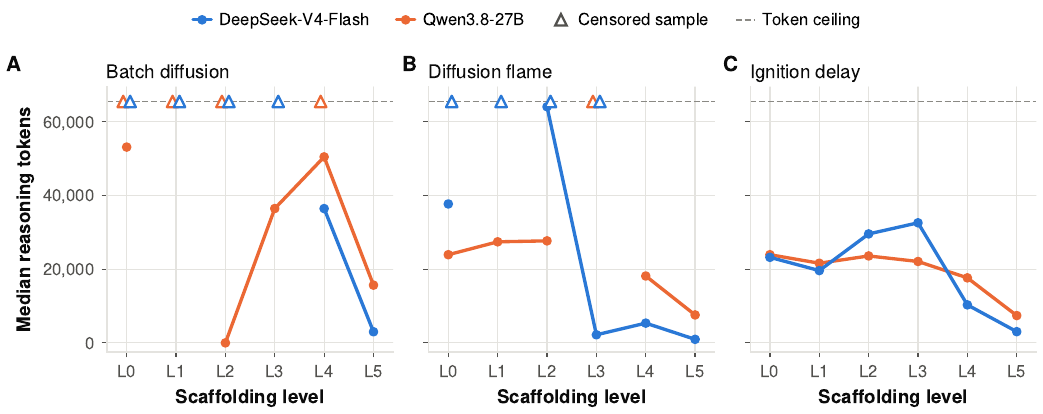}
\caption{Median reasoning-token lengths for six scaffold levels. L0: task and documentation; L1: unfilled sketch; L2: filled sketch; L3: typed operations; L4: executable mappings for half the operations; L5: all mappings. Each task, level, and model uses two repeated temperature-zero API requests with a 65,536-token ceiling. Triangles denote censored requests; medians use uncensored responses. Scaffolds are derived from accepted programs.}
\label{fig:scaffold}
\end{figure}

The implementation information supplied to the neural generator is varied while retaining the task and documentation (Fig.~\ref{fig:scaffold}). The six levels add no scaffold (L0), an unfilled sketch (L1), resolved arguments (L2), typed intermediate operations (L3), executable mappings for half the operations (L4), and all mappings (L5). The mapping code specifies the library calls that realize an operation, such as constructing a flame object or extracting its velocity. Each model--level acceptance count is out of six requests: two for each of three tasks.

Supplying complete mappings increases accepted DeepSeek replies from 2/6 at L0 to 6/6 at L5, and Qwen replies from 1/6 to 6/6. DeepSeek's median reasoning length among uncensored replies rises from 26,825 tokens at L0 to 42,768 at L2, then falls to 1,708 at L5. Qwen's corresponding medians are 24,501, 24,758, and 8,966. Censored requests decrease from three for DeepSeek and one for Qwen at L0 to none at L5. The sketch and resolved arguments alone therefore reduce reasoning-token counts less consistently than the complete executable mappings. This experiment measures the effect of supplying mappings extracted from accepted programs; the work required to obtain those mappings is outside the intervention.

\subsubsection{Controlled resolution of argument positions}
\begin{figure}[!htbp]
\centering
\includegraphics[width=0.99\linewidth,height=0.76\textheight,keepaspectratio]{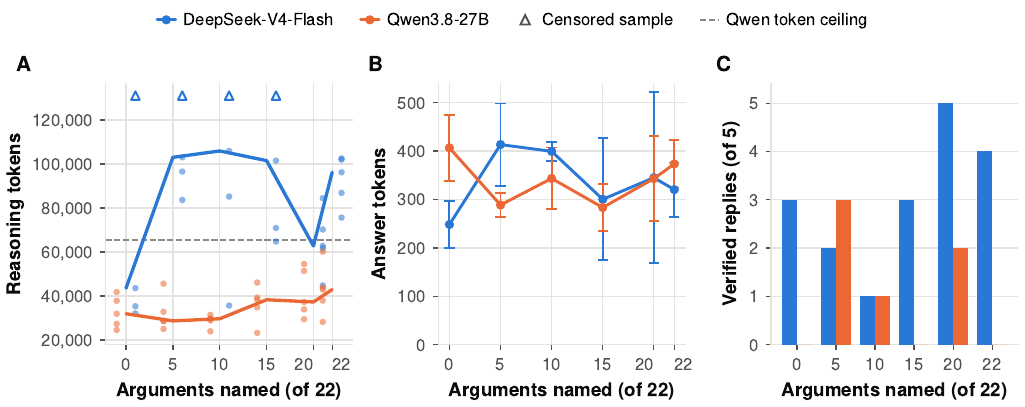}
\caption{Progressive restoration of 22 argument positions in a fixed counterflow-premixed sketch, with five requests per level and model. (A) Reasoning-token lengths and censoring; (B) answer-token lengths; (C) accepted replies. DeepSeek uses a 131,072-token ceiling and Qwen 65,536. Positions are restored in a fixed order. The earlier DeepSeek experiment at 65,536 tokens appears in the supplement.}
\label{fig:holeladder}
\end{figure}

To isolate the amount of argument information, one counterflow-premixed sketch is held fixed while its 22 argument positions are progressively supplied (Fig.~\ref{fig:holeladder}). With five requests at each level, Qwen's median reasoning length is 31,922 tokens with no positions supplied and 42,929 with all positions supplied, an increase of 34.5\%. Intermediate medians at 5, 10, 15, and 20 positions are 28,675, 29,643, 38,286, and 37,283. All 30 replies finish within the 65,536-token ceiling.

At the 131,072-token ceiling, DeepSeek's medians for the same six levels are 43,564, 103,042, 105,936, 101,538, 62,748, and 96,245. Eight of 30 requests reach the ceiling, compared with 18 of 30 in the earlier experiment at 65,536. At most two replies are censored at any level of the higher-budget experiment, leaving each five-request median uncensored. Neither model shows a monotonic reduction in reasoning length as more arguments are supplied; answer length and acceptance also lack a simple monotonic trend. Together with the mapping experiment, this result shows that counting unresolved argument positions alone does not predict the generation effort for this scientific implementation.

\subsection{Acceptance outcomes and computational expenditure}\label{sec:cost}
\subsubsection{Acceptance across models and scientific tasks}
The two procedures produce similar aggregate acceptance counts under the tested budgets (Table~\ref{tab:outcomes}). Neuro-symbolic synthesis accepts 61/70 runs with DeepSeek, 55/70 with Qwen, and 57/70 with GLM. The corresponding ten-round neural baselines accept 58/70, 58/70, and 59/70. Two-sided Fisher exact $p$-values are 0.637, 0.669, and 0.823. The three-round GLM baseline, matched to the neuro-symbolic nominal token ceiling, accepts 50/70 runs compared with 57/70 for neuro-symbolic synthesis ($p=0.232$). These estimates place the procedures in a similar range on this task set; their uncertainty is shown by the confidence intervals.

\begin{table}[htbp]
\centering
\caption{Acceptance across seven Cantera tasks. Each task has ten runs per configuration. Percentages and exact 95\% Clopper--Pearson confidence intervals (CI) use all 70 runs per column. Neuro-symbolic synthesis (NS) and the three-round neural baseline (N3) have a nominal allocation of 196,608 completion tokens per run. The ten-round neural baseline (N10) has a nominal allocation of 655,360.}
\label{tab:outcomes}
\rmfamily\fontsize{8.8}{11.7}\selectfont
\renewcommand{\arraystretch}{1.34}
\setlength{\tabcolsep}{2pt}
\begin{tabular*}{\linewidth}{@{\extracolsep{\fill}}l*{7}{c}@{}}
\toprule
& \multicolumn{2}{c}{\textbf{DeepSeek}} & \multicolumn{2}{c}{\textbf{Qwen}} & \multicolumn{3}{c}{\textbf{GLM}} \\
\cmidrule(lr){2-3}\cmidrule(lr){4-5}\cmidrule(l){6-8}
\textbf{Task} & \textbf{NS} & \textbf{N10} & \textbf{NS} & \textbf{N10} & \textbf{NS} & \textbf{N10} & \textbf{N3} \\
\midrule
Ignition delay & 9 & 10 & 10 & 10 & 10 & 10 & 9 \\
Laminar flame speed & 10 & 10 & 10 & 10 & 9 & 10 & 10 \\
Diffusion flame & 10 & 10 & 9 & 9 & 10 & 10 & 5 \\
Counterflow premixed & 9 & 8 & 9 & 7 & 9 & 9 & 8 \\
Extinction strain & 9 & 10 & 7 & 10 & 9 & 10 & 8 \\
Shock-tube species & 10 & 10 & 10 & 10 & 8 & 10 & 10 \\
Pressure continuation & 4 & 0 & 0 & 2 & 2 & 0 & 0 \\
\midrule
Total (of 70) & 61 & 58 & 55 & 58 & 57 & 59 & 50 \\
Acceptance (\%) & 87.1 & 82.9 & 78.6 & 82.9 & 81.4 & 84.3 & 71.4 \\
95\% CI (\%) & 77.0--93.9 & 72.0--90.8 & 67.1--87.5 & 72.0--90.8 & 70.3--89.7 & 73.6--91.9 & 59.4--81.6 \\
\bottomrule
\end{tabular*}
\end{table}

\begin{figure}[!htbp]
\centering
\includegraphics[width=0.89\linewidth]{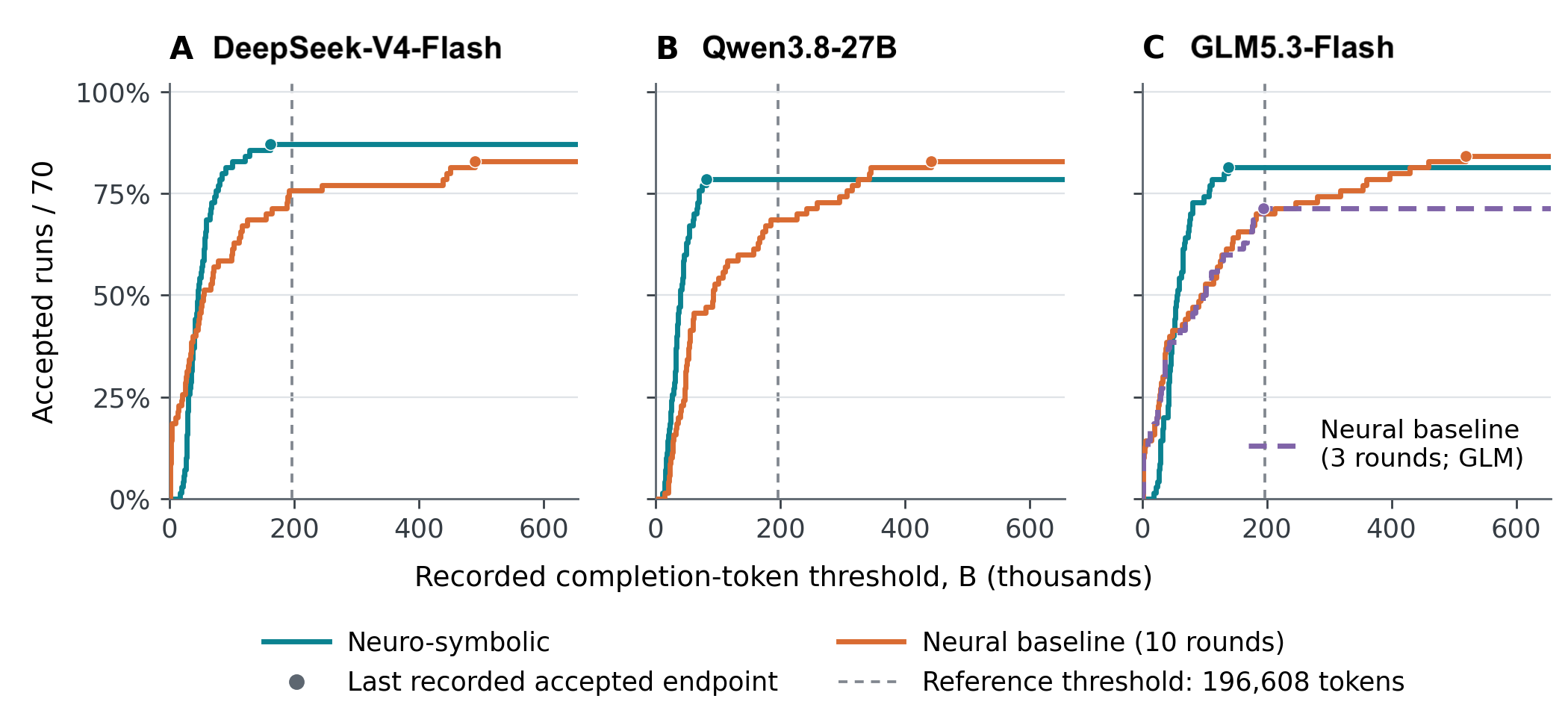}
\caption{Acceptance attained by recorded completion-token threshold for DeepSeek, Qwen, and GLM. Each curve counts accepted endpoints whose cumulative recorded usage does not exceed the horizontal coordinate, divided by all 70 runs in its configuration. Unsuccessful runs remain in the denominator. The vertical reference is $196{,}608$ tokens, and circles identify the last recorded accepted endpoint on each curve. The three-round neural baseline is a separate GLM configuration and appears only in the GLM panel. Curves summarize recorded endpoints, with final fractions held constant through the common plotting range; they do not predict outcomes under a changed request budget.}
\label{fig:budget-acceptance}
\end{figure}

The recorded-token curves give a complementary comparison at a common expenditure threshold (Fig.~\ref{fig:budget-acceptance}). 
As shown, at low token thresholds (approximately 40,000 for DeepSeek and 50,000 for GLM), direct generation achieves higher acceptance, as simpler tasks can be solved in a single short response, while neuro-symbolic synthesis incurs the initial cost of generating a structured design. At $B=196{,}608$ completion tokens per run, the neuro-symbolic and ten-round neural-baseline acceptance counts are 61/70 and 53/70 for DeepSeek, 55/70 and 48/70 for Qwen, and 57/70 and 49/70 for GLM. All 61 accepted DeepSeek neuro-symbolic endpoints lie below this threshold. Five additional DeepSeek neural-baseline endpoints are accepted only after exceeding it, bringing the full-run total to 58/70. These counts describe acceptance attained in the recorded runs. The separately executed three-round GLM baseline reaches 50/70 within the same threshold and is shown separately.

Acceptance varies substantially across tasks (Table~\ref{tab:outcomes}). Under the original combustion allocation of 196,608 nominal neuro-symbolic tokens, pressure continuation succeeds in 4/10, 0/10, and 2/10 neuro-symbolic runs for DeepSeek, Qwen, and GLM, compared with 0/10, 2/10, and 0/10 ten-round baseline runs. This calculation requires initialization from the pressure-scaled state of a preceding solve. By comparison, shock-tube species prediction succeeds in 10/10 runs in five of these six configurations and 8/10 in GLM neuro-symbolic synthesis. Extinction strain and counterflow-premixed flames contribute further procedure-dependent differences. The task-level results locate the principal difficulty in constructing particular sequences of scientific-library operations.

\subsubsection{Completion-token expenditure and model dependence}
The difference in completion-token expenditure is larger than the difference in acceptance. For an experimental configuration with completion usage $c_i$ in run $i$ and accepted-run set $V$, expenditure per accepted run is defined as
\begin{equation}
K=\frac{\sum_{i=1}^{70}c_i}{|V|}.
\label{eq:cost}
\end{equation}
The numerator includes unsuccessful runs. Neuro-symbolic synthesis uses 60,036, 61,116, and 60,851 tokens per accepted run for DeepSeek, Qwen, and GLM, respectively; the ten-round baselines use 219,051, 212,961, and 233,846. The baseline-to-neuro-symbolic ratios are 3.65, 3.48, and 3.84. Under the equal nominal ceiling, the three-round GLM baseline uses 140,244 tokens per accepted run, a factor of 2.30 above neuro-symbolic synthesis. These are full-procedure comparisons, including the recorded generation and repair calls. The principal ten-round comparisons use different nominal allocations; the additional GLM comparison matches the nominal total allowance.

\begin{figure}[!htbp]
\centering
\includegraphics[width=0.74\linewidth,height=0.76\textheight,keepaspectratio]{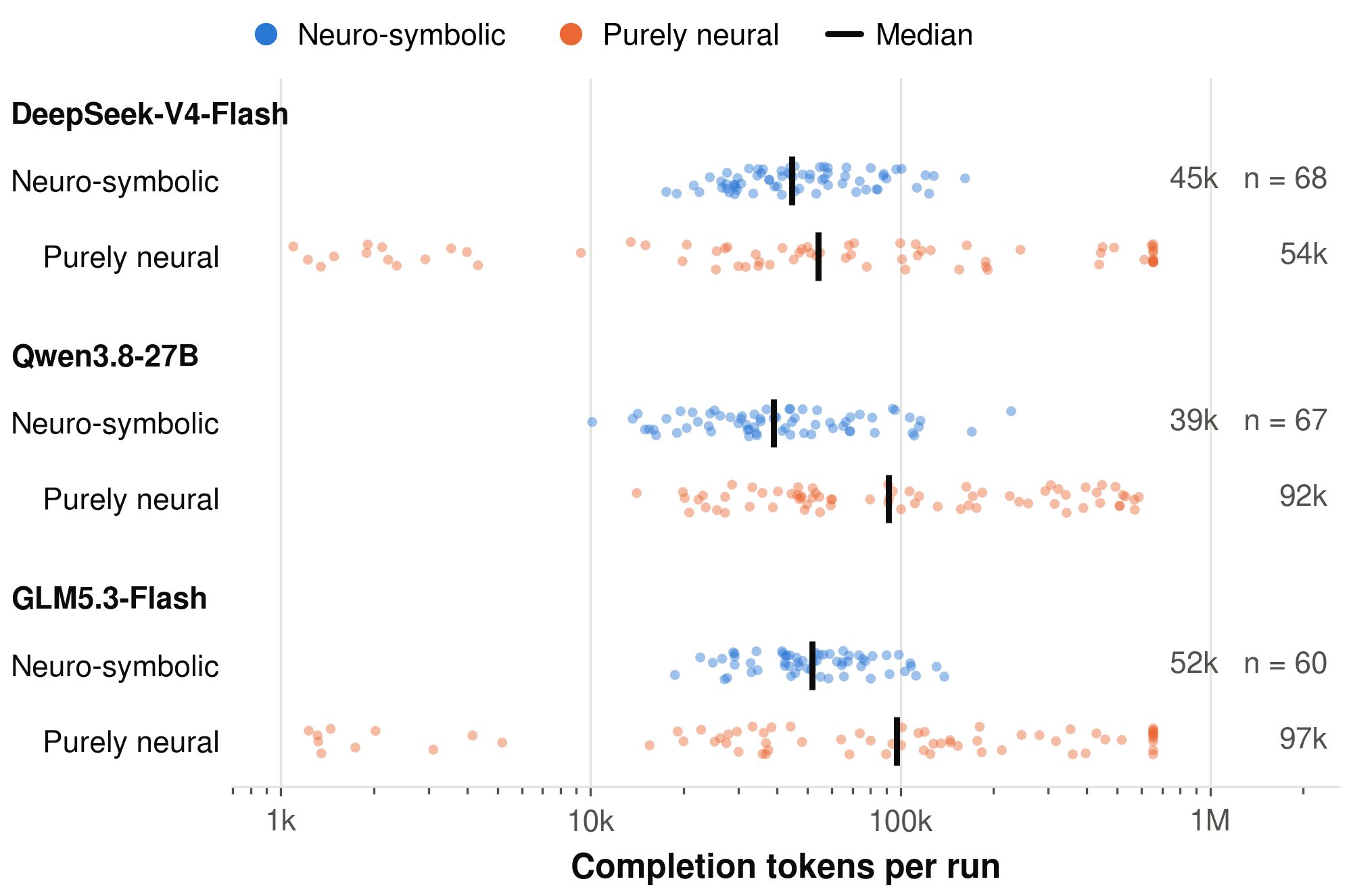}
\caption{Run-level completion-token distributions for the three model configurations. The logarithmic scale uses positive service-reported usage; sample sizes and displayed-run medians are given in the panels.}
\label{fig:spread}
\end{figure}

The three neuro-symbolic estimates differ by 1,080 tokens per accepted run, or 1.8\% of their mean, whereas the ten-round baseline estimates span 20,885 tokens, or 9.4\% of their mean. Run-level distributions complement these aggregate comparisons (Fig.~\ref{fig:spread}): the baselines have longer upper tails, including unsuccessful runs with high token expenditure. Accounting for these failures in $K$ captures work that a summary restricted to accepted runs would omit. Supplementary Section S6 reports the corresponding round counts and upper-tail distributions.

The neuro-symbolic procedure evaluates multiple completions of a design through translation, enumeration, and execution, reusing the same model-generated structure. The neural baseline instead generates a complete program in each round. This allocation of work is consistent with the expenditure difference. The mapping intervention also shows that executable library knowledge changes how much reasoning the generator performs. The practical result therefore concerns the full synthesis workflow, whose representation, mappings, search, and stopping rules act together.

\section{Discussion}\label{sec:discussion}
\subsection{Type-directed construction, proposal adequacy, and numerical feedback}
The framework makes the interface between generation and execution explicit. A model supplies the program structure and implementation alternatives, declared types determine compatible argument choices, and numerical tests distinguish their observed behavior. This organization permits several implementations to be examined under one design and makes the alternatives available to search recoverable. Its methodological value is therefore both constructive and analytical: the same representation used to synthesize a program supports the assessment of proposal adequacy, numerical feedback, and repair. Types constrain declared interfaces, while state-dependent library behavior remains part of the execution problem.

The reconstruction separates two causes of unsuccessful search. An exhausted proposal has no accepted completion under its permitted implementations and evaluation protocol. A truncated proposal leaves the possibility of acceptance unresolved. This distinction identifies whether additional search within the existing space can introduce an untested implementation or whether the design must change. The retrospective endpoint comparisons describe where selected accepted programs occur, while the exhausted-round feasibility analysis shows an association between model scores and numerical return. Neither observation implies that scalar error provides a graded route through the candidate space.

The numerical results complement prior work on neutral program transformations and observational similarity \citep{petke2023gin,feser2023metric}. A scalar discrepancy differentiates implementation choices only when those choices alter the returned feedback. In the counterflow-premixed example, several gas-object assignments share the same wrong error before an accepted assignment is reached. Exceptions remove the scalar comparison but can still expose an incompatible argument or library operation. The pressure-continuation study illustrates this distinction: successful repairs remove a common parsing failure, while distance to other runs' accepted programs does not consistently decrease. Thus, the limited numerical gradient and the usefulness of exception diagnostics are compatible findings.

\subsection{Code representation and solution regions}
The atlas provides a common display of executed candidates, their errors, and repair paths. Its low regions depend on the observed accepted programs, the embedding, and the smoothing bandwidth. The discrete argument lattice supplies a complementary view in which the candidate choices are explicit, although the unexecuted assignments remain unlabeled. These views support statements about the sampled implementations and their measured feedback. They do not establish the topology of the full accepted set. Similarly, the pressure-continuation result concerns approach toward a shared region under the chosen representation; separate local solution islands remain compatible with it.

\subsection{Executable scientific-library information and resource use}
The typed representation constrains candidate construction and makes the available alternatives explicit. Its executable mappings also supply implementation information that a complete-program generator must otherwise construct. The scaffolding and argument-resolution experiments distinguish these roles: supplying library realizations is associated with lower reasoning-token counts among uncensored responses more consistently than resolving argument positions alone. The documentation interventions further show that responses to inconsistent interface information depend on both the model and the program representation.

The completion-token comparison measures the full procedures under their stated budgets, including unsuccessful runs and recorded repair calls. The recorded-token curves locate accepted endpoints within a common expenditure threshold. The separately executed GLM control shows that lower expenditure per accepted run persists when the nominal total allowance is matched. Request sizes, numbers of revisions, local execution, and stopping behavior still differ. The lower expenditure is consistent with assigning some implementation work to deterministic translation, enumeration, and local execution, but representation and supplied mappings also differ. The measured saving therefore cannot be assigned separately to typing or enumeration without matched component experiments. The practical result is the observed expenditure per accepted implementation on the specified task set, together with an inspectable account of the alternatives searched.

\subsection{Scope and limitations}
The five-domain comparison used one task per library and one model. Its acceptance difference depends on the selected procedures and the handling of truncated responses. In particular, the frequent truncation of direct generation on Cantera limits the conclusions that can be drawn about the numerical procedures the model could implement with longer responses.

Three further boundaries apply to the detailed combustion study. First, the seven calculations share Cantera and finite reference tests; acceptance applies to those tests and does not establish correctness for arbitrary inputs or validate the physical model independently. Second, first-acceptance stopping leaves many candidate outcomes unknown, and the six-run pressure-continuation analysis examines a limited set of repairs in one code representation. Third, the principal ten-round comparisons use different nominal token allowances, while the GLM control matches that allowance without matching the request schedule or local execution work. The controlled generation experiments also contain few tasks and censored responses. Completion-token usage excludes local execution work, and incomplete service usage records limit some totals. Within these boundaries, the experiments distinguish proposal exhaustion, sparse numerical feedback, diagnostic failure removal, and the contribution of executable implementation information.

\section{Conclusions}\label{sec:conclusion}
A type-directed neuro-symbolic framework, \textbf{PANSci}, was developed to construct and examine scientific-library programs. Model-generated designs were converted into finite families of implementations with type-compatible argument bindings, with numerical testing and diagnostic feedback used to select programs and repair designs. Across five multistep scientific calculations under a common token ceiling, neuro-symbolic synthesis yielded 34 accepted runs in 50 attempts and direct generation yielded 11. In the detailed combustion study, this representation enabled the discovery and repair of accepted combustion programs to be studied together with the alternatives available to search. Reconstruction distinguished proposals that exhausted their available implementations from searches that left candidates unvisited. Fourteen of the 17 unsuccessful runs that reached search exhausted every proposal, including eight pressure-continuation runs. The observed accepted endpoints occurred early under the original ordering, while the feasibility analysis of exhausted rounds identified implementation choices that affected execution but remained tied under the model scores.

Numerical error was frequently unavailable or repeated across distinct implementations. Exceptions occurred in 87.2\% of executed candidates, and 66 of 116 accepted runs with preceding executions obtained no earlier numerical result. The numerical atlas and explicit argument-choice lattice showed that acceptance can follow repeated errors without a preceding sequence of numerical improvement. In the pressure-continuation case, successful repairs removed a shared implementation failure but did not consistently approach the accepted programs of other runs in the code representation.

The information interventions distinguished executable library mappings from program structure and resolved argument positions. Across the three model configurations, the complete neuro-symbolic procedure used approximately 71--74\% fewer completion tokens per accepted run than ten-round direct generation under the specified request allocations, with similar observed acceptance counts. For these calculations, the explicit representation made it possible to relate that practical outcome to the candidate spaces, the feedback returned during execution, and the changes introduced by repair. 
These relations also indicate where such systems can be improved. Since most unsuccessful searches exhausted their proposals, repair strategies that enlarge or restructure the candidate space are likely to be more effective than larger search budgets. Since exceptions were far more frequent than numerical discrepancies, diagnostics derived from execution failures are a natural basis for ordering candidates and directing repair, including the argument assignments left tied by the model scores. The reduction in reasoning associated with executable library mappings further suggests that validated mappings could be reused across tasks. 
Testing multiple procedures within each additional library and varying the model and retry policy independently would help separate task difficulty from the effects of the generation protocol.
Combined with formal verification in proof assistants such as Lean, where type-level specifications would restrict what is searched and numerical tests would decide among what remains, the explicit candidate spaces offer a route to scientific program synthesis that is both provable in structure and tested in value.



\section*{Conflict of Interest Statement}
The authors declare that the research was conducted in the absence of any commercial or financial relationships that could be construed as a potential conflict of interest.

\section*{Author Contributions}
\noindent VS: conceptualization, formal analysis, investigation, methodology, software, validation, visualization, writing—original draft, writing—review and editing\\
ZG: conceptualization, formal analysis, investigation, methodology, software, validation, writing—review and editing\\
XW: conceptualization, formal analysis, investigation, software, validation, writing—review and editing \\
VR: conceptualization, formal analysis, investigation, funding acquisition, methodology, project administration, resources, supervision, writing—review and editing

\section*{Acknowledgements}
This work was supported by the Center for Prediction, Reasoning, and Intelligence for Multiphysics Exploration (C-PRIME), a PSAAP-IV project funded by the Department of Energy, grant number DE-NA0004264 (program manager: Dr.\ David Etim).

The authors used MACH2 AI platform~\cite{sharma2026mach2} to help write the test and plotting scripts, and optimize the code. All simulations, results, and text were reviewed and verified by the authors, who take full responsibility for the content of this paper.


\section*{Data Availability Statement}
The run records, generated designs and programs, and analysis scripts supporting the conclusions of this article will be made available by the corresponding author upon reasonable request.


\newpage
\bibliographystyle{unsrtnat}
\bibliography{references_cprime}
\end{document}